\documentclass[conference]{IEEEtran}

\usepackage{cite}
\usepackage{amsmath,amssymb,amsfonts}
\usepackage{algorithmic}
\usepackage{graphicx}
\usepackage[caption=false,font=footnotesize]{subfig}
\usepackage{tcolorbox}
\usepackage{textcomp}
\usepackage[table]{xcolor}
\usepackage{booktabs}
\usepackage{multirow}
\usepackage{url}
\usepackage{array,stfloats}
\usepackage[hidelinks]{hyperref}

\newcommand{\takeaway}[2]{%
  \par\smallskip
  \noindent\colorbox{blue!8}{%
    \parbox{\dimexpr\linewidth-2\fboxsep\relax}{%
      \textbf{Takeaway #1.} #2%
    }}%
  \par\smallskip
}

\usepackage{tabularx,longtable,needspace,listings,placeins}
\tcbuselibrary{breakable,skins}

\begin{document}

\title{dfArena: An Empirical Study of Coding Agent Behavior in DataFrame Programming}

\author{\IEEEauthorblockN{Weizheng Lu}
\IEEEauthorblockA{\textit{Renmin University of China} \\
luweizheng@ruc.edu.cn}
\and
\IEEEauthorblockN{Zhaoyang Ma}
\IEEEauthorblockA{\textit{Renmin University of China} \\
2024202938@ruc.edu.cn
}
\and
\IEEEauthorblockN{Yanjie Gao}
\IEEEauthorblockA{\textit{Microsoft Research Asia} \\
yanjga@microsoft.com
}
\and[\hfill\mbox{}\par\vspace{1em}\mbox{}\hfill]
\IEEEauthorblockN{Wei Lu}
\IEEEauthorblockA{\textit{Renmin University of China} \\
lu-wei@ruc.edu.cn}
\and
\IEEEauthorblockN{Yueguo Chen}
\IEEEauthorblockA{\textit{Renmin University of China} \\
chenyueguo@ruc.edu.cn}
}

\maketitle

\begin{abstract}
As enterprises increasingly adopt AI agents for data analytics, coding agents are emerging as a natural-language interface for building DataFrame-based analysis and preparation workflows.
In practice, users may start with unclear requests, refine them through multiple rounds of interaction, and target backends beyond widely used pandas, such as PySpark.
In this setting, it remains unclear how reliably agents interpret users' requirements and generate correct DataFrame programs across backends.
We present dfArena, an evaluation framework for agentic DataFrame programming. 
It comprises 472 curated workloads from DataAgentBench, PrepBench, and PandasBench, covering natural-language-driven DataFrame generation and pandas workflow migration. 
We evaluate configurations based on five models and three agent harnesses on pandas, Polars, Ibis, and PySpark, examining correctness, human-agent interaction behavior, failure mechanisms, and API cost.
Our findings reveal three patterns.
First, as model capability improves, the main bottleneck shifts from code implementation toward requirement interpretation; with users' clarified requirements, DataFrame backends' differences pose little obstacle to the strongest model.
Second, user clarification can help agents resolve unclear requirements, but imprecise replies can be harmful, particularly for strong models.
A reusable clarification skill improves the weaker evaluated model's accuracy but provides no gain for the strongest model, suggesting that it may already possess some of the clarification capabilities described by the skill.
Third, when the budget allows, stronger models can offer better value on harder workloads.
These findings inform when to rely on coding agents, how to communicate analytical requirements, and how to select models and harnesses.
We release the evaluation framework, curated tasks, datasets, results, and agent trajectories at https://github.com/luweizheng/dfArena.
\end{abstract}


\section{Introduction}
\label{sec:introduction}

DataFrames are widely used for data analysis, cleaning, and preparation~\cite{petersohn2020Towards,mozzillo2025Evaluation,abdikhan2026PandasCorpus}.
Pandas offers a flexible interface for these tasks, while systems such as Polars or PySpark provide alternative execution models for performance needs~\cite{polarsDocs,armbrust2015Spark,ibisDocs}.
Using these systems traditionally requires analysts to learn their interfaces and adapt existing workflows.
Large language models (LLMs) and coding agents offer another way to program them: users can describe an analysis in natural language (NL) or ask an agent to migrate an existing program.
Agents can inspect data, generate code, and revise implementations using execution feedback~\cite{yao2023ReAct,zhang2024ReAcTable,codexApp2026,opencodeGitHub}.
This raises a practical question: \emph{How reliably can coding agents program DataFrames for real-world workloads?}

To produce correct results, agents must both understand the intended task and implement it correctly on the target DataFrame system.
In practice, users' NL requests may be unclear, resulting in multiple interpretations that produce different results~\cite{xu2026PrepBench}.
Clarifying these requirements often requires multiple rounds of interaction between users and agents.
For example, a request to remove duplicate attendee records may not specify whether to keep the latest record or the one with the highest fee~\cite{xu2026PrepBench}.
Both choices can produce executable programs, but they retain different records and may lead to different results.
DataFrame backend differences introduce another challenge: APIs, semantics, and execution modes may differ across systems~\cite{petersohn2020Towards,polarsPandasGuide}.
Prior studies highlight the difficulty of preserving pandas semantics when migrating workflows to alternative backends~\cite{petersohn2020Towards,broihier2025PandasBench}.
Correctness therefore requires more than generating code that runs.

Existing benchmarks examine several aspects of automated data processing.
Text-to-SQL benchmarks evaluate database-grounded questions and enterprise workflows~\cite{li2023Can,lei2025Spider}, while data-science benchmarks assess code generation and analytical problem solving~\cite{lai2023DS1000,hu2024InfiAgentDABench,jin2025ELTBench}.
PandasBench provides real Kaggle workflows for evaluating pandas API compatibility~\cite{broihier2025PandasBench}.
DataAgentBench (DAB) includes enterprise-inspired analytical tasks with heterogeneous data and domain knowledge~\cite{ma2026DataAgentBench}.
PrepBench studies data preparation and interactive clarification of ambiguous requirements~\cite{xu2026PrepBench}.
These resources provide a basis for studying DataFrame agents.
However, to our knowledge, no prior work has systematically evaluated how reliably coding agents generate DataFrame programs across backends.
This requires examining not only whether agents generate correct code from clear requirements, but also how users and agents interact to clarify requirements that are initially unclear or ambiguous.
We present \textbf{dfArena}, an evaluation framework for agentic DataFrame programming. 
It is built on 472 curated workloads from DAB, PrepBench, and PandasBench.
We consider two settings: \emph{NL-driven DataFrame Generation} (NLDG), which starts from a user query and data, and \emph{Pandas Workflow Migration} (PWM), which starts from an existing pandas workflow.
NLDG compares initial requests (\textit{Direct}), multi-turn clarification (\textit{Interactive}), and complete requirements supplied upfront (\textit{Clarified}).
PWM considers direct code transpilation and semantic regeneration from recovered natural-language specifications.
We validate generated outputs against task references and analyze failures using execution records and agent trajectories.
The study covers four DataFrame backends and multiple models and agent harnesses, organized around three Research Questions (RQs):
\begin{itemize}
  \item \textbf{RQ1: Reliability.} How reliably do agents generate DataFrame programs across backends, and why do they fail?
  \item \textbf{RQ2: Human--Agent Interaction.} How does multi-turn interaction affect agents' ability to solve tasks with unclear requirements, and how can users communicate these requirements more effectively?
  \item \textbf{RQ3: Practical Trade-offs.} How do model and harness choices affect accuracy and cost?
\end{itemize}

Our results reveal three practical findings.
First, as model capability improves, the main bottleneck shifts from code implementation toward interpreting users' requirements and intent. With clarified requirements, differences in DataFrame APIs and semantics pose little obstacle to the strongest evaluated model, while other models still make substantial implementation errors.
Second, user clarification can help resolve ambiguous requirements, but imprecise replies can also undermine otherwise successful analyses, particularly for strong models. A clarification skill helps the weaker evaluated model but provides no accuracy gain for the strongest model, suggesting that strong models may already possess some of these capabilities.
Third, when the budget allows, stronger models can offer better value on harder workloads.

Our contributions are threefold:
\begin{itemize}
  \item A reusable evaluation framework supporting different agents and DataFrame backends, together with a curated and verified corpus of agentic DataFrame workloads.
  \item An empirical study of how DataFrame backends, human--agent interaction, and model and harness choices affect correctness and cost.
  \item Findings on the capabilities and limitations of coding agents for DataFrame tasks, informing how practitioners use agents for DataFrame programming and where model developers can improve their capabilities.
\end{itemize}

To support reproducibility and further analysis, we open-source the evaluation framework and release the task queries, datasets, experimental results, and agent trajectories at \url{https://github.com/luweizheng/dfArena}.

\section{Background and Motivation}
\label{sec:background}

We first introduce DataFrame programming and the role of coding agents in data engineering, then motivate the study of their reliability on real-world workloads.

\subsection{DataFrame Programming}

A DataFrame is a two-dimensional tabular data structure whose columns can have different data types~\cite{petersohn2020Towards}.
As one of the most popular DataFrame systems, pandas~\cite{pandasGitHub} combines spreadsheet-like manipulation with SQL-style relational operations, making it well suited to exploratory data analysis and a de facto standard for tabular data science in Python~\cite{petersohn2020Towards,broihier2025PandasBench}.
Although modern SQL systems support many of the same operations, pandas integrates them into an interactive interface.
For example, data analysts can use \texttt{map} and \texttt{apply} to implement task-specific transformations, such as parsing irregular text fields or classifying records according to business rules. 
Pandas also provides built-in operations for handling missing values, strings, and dates, simplifying common data-preprocessing tasks.
Together, these capabilities make pandas widely used for data analysis and preparation~\cite{broihier2025PandasBench,abdikhan2026PandasCorpus}.

However, pandas was originally designed for single-core, in-memory computation and is not suited for large datasets in enterprise data analysis~\cite{petersohn2020Towards}.
To address these limitations, the community has developed a range of DataFrame interfaces and systems.
For example, PySpark exposes Spark's distributed processing engine through a DataFrame API~\cite{armbrust2015Spark}, while Polars uses a Rust-based engine that optimizes lazy queries and automatically parallelizes workloads across CPU cores~\cite{polarsDocs}.
The APIs of both DataFrame systems differ from pandas~\cite{sparkSqlGuide,polarsPandasGuide}.
Other systems, including Modin~\cite{petersohn2021Flexible}, Dask~\cite{rocklin2015Dask}, and Xorbits~\cite{lu2024Xorbits,lu2025Decentralized}, aim to be compatible with pandas while supporting parallel or distributed execution.
However, these systems do not fully reproduce pandas API coverage~\cite{broihier2025PandasBench}.
For human analysts, adopting these systems requires learning unfamiliar system configurations or interfaces and adapting existing workflows~\cite{polarsPandasGuide,broihier2025PandasBench}.


\subsection{Data Engineering in the LLM Era}

Traditionally, data analysis has been driven by human analysts who iteratively acquire, clean, transform, and explore data to support visualization and modeling~\cite{kandel2012Enterprise,kim2018Data,rule2018Exploration,yan2020AutoSuggest,abdikhan2026PandasCorpus}.
Large language models (LLMs) and coding agents enable users to build and revise data-processing programs through NL instructions.
Coding agents can generate code, invoke tools, and use execution feedback to revise their implementations~\cite{yao2023ReAct,claudeCode2026,codexApp2026}.
Research on text-to-SQL, data-analysis agents, and data-science code generation demonstrates the capabilities of LLMs and agents in generating and executing data-processing code~\cite{pourreza2025chasesql,hu2024InfiAgentDABench,lai2023DS1000}.
In this setting, human work increasingly includes specifying requirements and reviewing generated artifacts~\cite{abrahao2025Software}.



\subsection{Motivation}

In practice, users interact with coding agents through natural language.
Their initial requests may be vague, ambiguous, or incomplete, leaving some requirements or business rules unspecified~\cite{xu2026PrepBench}.
The target DataFrame backend may be a system such as PySpark rather than pandas, requiring agents to work with different APIs and execution semantics~\cite{sparkSqlGuide}.
Existing benchmarks evaluate LLMs and agents on several aspects of data engineering.
BIRD and Spider 2.0 assess text-to-SQL workflows~\cite{li2023Can,lei2025Spider}.
DataAgentBench evaluates data agents on enterprise-inspired tasks involving multi-database integration, inconsistent join keys, unstructured text processing, and domain knowledge~\cite{ma2026DataAgentBench}.
PrepBench derives data-preparation tasks from the Tableau Prep weekly challenges and analyzes the interactive disambiguation process~\cite{xu2026PrepBench}.
Both studies evaluate agents that generate pandas code, but do not provide an in-depth analysis of their ability to handle real-world DataFrame tasks.
To address this gap, we systematically investigate whether coding agents can generate reliable DataFrame code for real-world workloads.
Our findings inform when and how practitioners can rely on coding agents for DataFrame tasks and how to interact with agents.

\section{Evaluating Agentic DataFrame Programming}
\label{sec:method}

\begin{figure*}[t]
  \centering
  \includegraphics[width=0.88\textwidth]{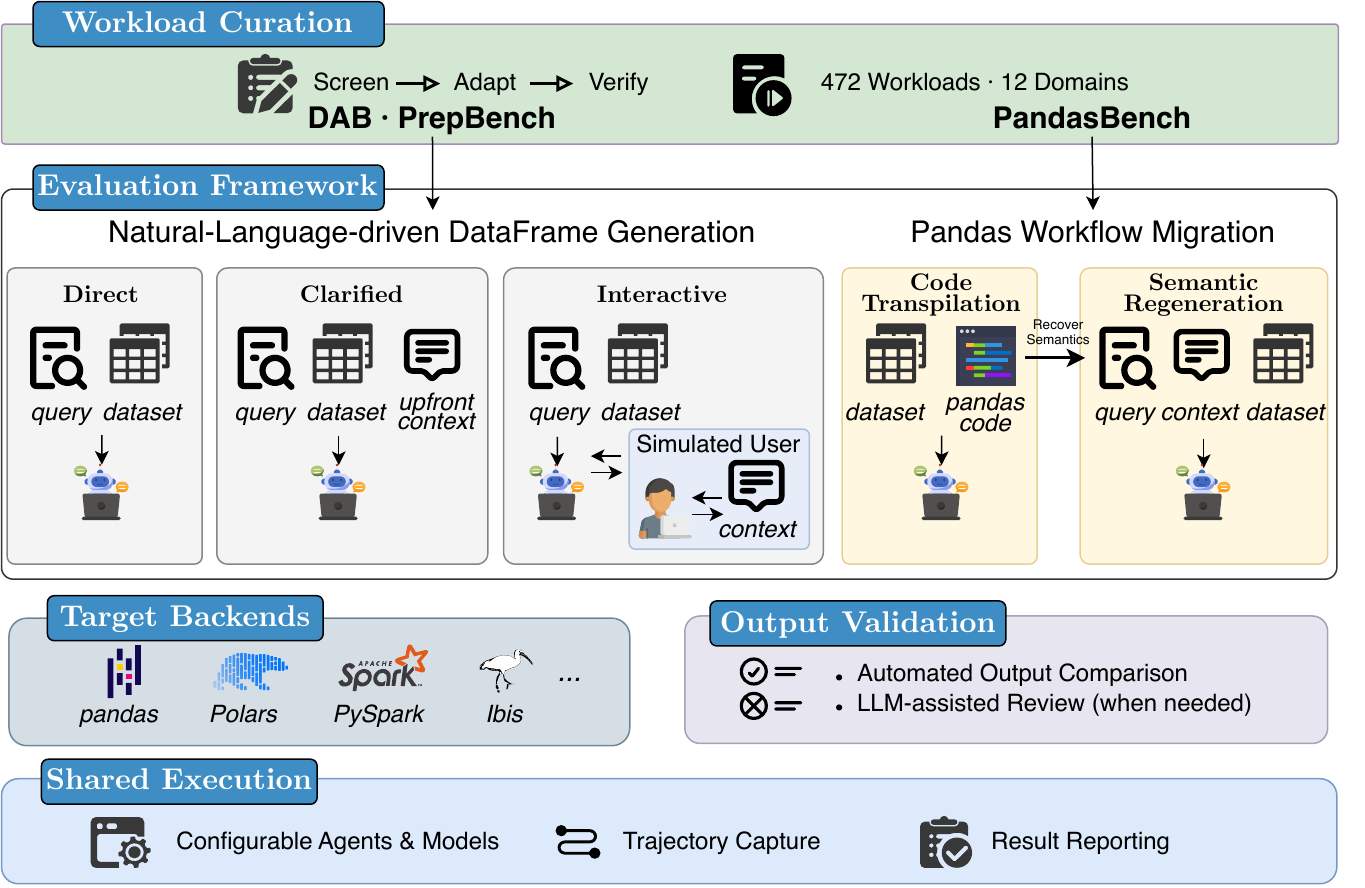}
  \caption{Overview of our evaluation framework. NL-driven DataFrame Generation uses three modes: Direct, Clarified, and Interactive. Pandas Workflow Migration includes code transpilation and semantic regeneration. Generated programs execute on target DataFrame backends, and their outputs are compared with task references, with LLM-assisted review where applicable.}
  \label{fig:framework}
\end{figure*}

This section defines the problem settings, describes workload curation, and presents the generation and correctness-validation protocols.
Figure~\ref{fig:framework} summarizes our evaluation framework for agentic DataFrame programming.

\subsection{Problem Definition}

We study two settings: NL-driven DataFrame Generation (NLDG) and Pandas Workflow Migration (PWM).
Let $D$ denote the input dataset, which may contain multiple tables, $b$ the target DataFrame backend, and $A$ a coding agent.
The agent produces a program $P_b$, and $\operatorname{Exec}_b(P_b,D)$ denotes getting the execution output on $D$ using backend $b$.

\noindent\textbf{NL-driven DataFrame generation (NLDG).}
A task is specified by an NL query $q$, input data $D$, and available context $K$, such as business rules and domain knowledge.
The agent generates a program for backend $b$:
\begin{equation}
P_b = A(q,D,K;b).
\end{equation}

\noindent\textbf{Pandas workflow migration (PWM).}
A task provides an existing pandas workflow $P_{\mathrm{pd}}$ and its input data $D$.
We consider two migration strategies.
Code transpilation generates a target-backend program directly from the source workflow:
\begin{equation}
P_b = A(P_{\mathrm{pd}},D;b).
\end{equation}
Semantic regeneration instead recovers $q$ and $K$ from the source workflow and generates $P_b$ through the NLDG setting.
Both settings aim to produce outputs that satisfy the task requirements:
\begin{equation}
\operatorname{Exec}_b(P_b,D) \equiv_C Y^*,
\end{equation}
where $Y^*$ is the reference output, $C$ specifies requirements on values, schema, and ordering, and $\equiv_C$ denotes agreement under those requirements.
For PWM, the reference output is derived from executing $P_{\mathrm{pd}}$ on $D$.
Correctness concerns the required outputs rather than identical code or internal representations.

\subsection{Workload Curation}

\subsubsection{Sources and Characteristics}

We build our workload corpus from three real-world benchmarks: DataAgentBench~\cite{ma2026DataAgentBench}, PrepBench~\cite{xu2026PrepBench}, and PandasBench~\cite{broihier2025PandasBench}.
We select these recent benchmarks because their workloads are grounded in real-world analytical needs, span diverse application domains, and are closely related to DataFrame programming.
They involve challenges such as multi-step transformations, irregular data, and domain-specific requirements.
Table~\ref{tab:workload-overview} summarizes their sources, sizes, characteristics, and application-domain coverage.

\begin{table}[t]
\centering
\scriptsize
\setlength{\tabcolsep}{3pt}
\renewcommand{\arraystretch}{1.13}
\caption{Workload corpus overview.}
\label{tab:workload-overview}
\begin{tabular}{@{}>{\raggedright\arraybackslash}p{0.175\columnwidth}*{3}{>{\raggedright\arraybackslash}p{\dimexpr0.275\columnwidth-6pt\relax}}@{}}
\toprule
\textbf{Aspect} & \textbf{DAB} & \textbf{PrepBench} & \textbf{PandasBench} \\
\midrule
Source & Enterprise-inspired analytics & Preppin\textquotesingle\ Data challenges & Kaggle notebooks \\
\arrayrulecolor{black!30}\midrule[0.2pt]\arrayrulecolor{black}
Real-world grounding & Study of six enterprises & Practical preparation scenarios & User-written analysis workflows \\
\arrayrulecolor{black!30}\midrule[0.2pt]\arrayrulecolor{black}
Task input & $q,D,K$ & $q,D,K$ & $P_{\mathrm{pd}},D$ \\
\arrayrulecolor{black!30}\midrule[0.2pt]\arrayrulecolor{black}
Curated workloads & 104 & 295 & 73 \\
\arrayrulecolor{black!30}\midrule[0.2pt]\arrayrulecolor{black}
Characteristics & Data integration; irregular text; domain knowledge & Multi-step preparation; ambiguous requirements & Exploratory workflows; pandas semantics; custom Python logic \\
\arrayrulecolor{black!30}\midrule[0.2pt]\arrayrulecolor{black}
\# domains & 8 & 12 & 10 \\
\arrayrulecolor{black!30}\midrule[0.2pt]\arrayrulecolor{black}
Top 3 domains & Business (23.1\%)\par Public sector (19.2\%)\par Culture (19.2\%) & Business (49.2\%)\par Sports (13.9\%)\par Education (9.2\%) & Business (30.1\%)\par Culture (19.2\%)\par Finance (13.7\%) \\
\bottomrule
\end{tabular}
\par\smallskip
\raggedright We classify workloads into 12 application domains, assigning each workload one primary domain. Percentages for the top three domains are calculated within each benchmark.
\end{table}

\begin{itemize}
\item \textbf{DataAgentBench (DAB)} evaluates agents on enterprise-inspired analytical questions involving multiple databases, inconsistent join keys, unstructured text, and domain knowledge~\cite{ma2026DataAgentBench}.
The benchmark also provides dataset descriptions and hints containing domain knowledge and processing guidance.
\item \textbf{PrepBench} derives NL data-preparation tasks from the Preppin' Data weekly challenges for Tableau Prep users~\cite{xu2026PrepBench}.
Its tasks involve cleaning, joining, reshaping, and transforming tables, and include ambiguous requirements that may require clarification.
It also provides a disambiguation knowledge base and a user simulator for evaluating clarification through interaction.
\item \textbf{PandasBench} collects real-world Kaggle notebooks to evaluate pandas API compatibility and execution performance~\cite{broihier2025PandasBench}.
Its workloads cover exploratory analysis, cleaning, feature engineering, and aggregation.
The benchmark retains pandas computations and associated datasets while disabling non-DataFrame components such as plotting and machine-learning code.
\end{itemize}

\subsubsection{Adaptation and Validation}
We curate the source workloads by excluding overly simple tasks and workloads unrelated to DataFrame processing.
We check the availability and consistency of the input query and data.
For DAB, we export the input database tables to Parquet and remove database-specific instructions and descriptions while preserving the analytical requirements.
For PrepBench, we replace Tableau-specific instructions with DataFrame-oriented task descriptions and remove unrelated instructions (e.g., visualization) while retaining the data-processing requirements and ambiguities.

During curation, we identified errors in some task specifications and ground-truth outputs in the source benchmarks.
DAB and PrepBench use AI assistance in benchmark construction~\cite{ma2026DataAgentBench,xu2026PrepBench}, which may introduce AI hallucinations and human errors.
We therefore manually verified the task descriptions and ground-truth outputs for all retained workloads.
We also curate and verify supplementary context: dataset hints for DAB, and complete task descriptions and a disambiguation knowledge base for PrepBench.
This supplementary context clarifies requirements that may be missing or ambiguous in the initial queries of the source benchmarks.
Appendix~\ref{sec:appendix-framework} gives examples of the issues we corrected and explains why we left some initial requests unchanged.

\subsection{Evaluation Protocol}

We freeze the submitted program after generation and evaluate it against private references; evaluation feedback is not used for further repair.

\subsubsection{NL-Driven DataFrame Generation}

For DAB and PrepBench tasks, all modes provide the input data and public dataset descriptions. We vary how the agent receives task requirements across three modes (see \hyperref[sec:appendix-agent-prompts]{Appendix~\ref*{sec:appendix-framework}} for example prompts from DAB Direct and PrepBench Interactive runs).
\begin{itemize}
  \item \textbf{Direct.} The agent receives the initial query and cannot ask clarification questions. This represents a common non-interactive benchmark setting in which a prepared NL request is supplied directly to the agent to evaluate its ability to solve the task without further user input.
  \item \textbf{Clarified.} The agent receives the complete curated requirements, including the business rules and domain knowledge needed to determine the intended output, and cannot ask clarification questions. This mode evaluates the agent's ability to implement the task when sufficient requirements are provided upfront.
  \item \textbf{Interactive.} The agent starts with the same information as in Direct and can ask clarification questions while solving the task. A programmatic user simulator invokes GPT-6 Astra to answer these questions using the curated context, including business rules and domain knowledge that are initially hidden from the agent. The agent receives the answers rather than direct access to the full clarification material. This mode approximates practical interactions in which users communicate and refine their requirements over multiple exchanges.
\end{itemize}
All three modes share the same input data and intended output. Section~\ref{sec:findings} describes the experimental budgets and controlled comparisons.

\subsubsection{Pandas Workflow Migration}

We evaluate code transpilation and semantic regeneration on paired pandas workflows.
For code transpilation, the agent receives the source pandas code $P_{\mathrm{pd}}$ and dataset $D$.
For semantic regeneration, we recover a backend-neutral specification consisting of a query $q$ and context $K$ from the source pandas workflow and construct a validation plan.
After reviewing the specification and validation plan, we provide them, together with $D$ and the target backend, to the agent.
The two strategies reveal how source code or NL specifications affect agents' ability to preserve semantics across DataFrame backends.

\subsubsection{Correctness Validation}

We evaluate the observable outputs of each candidate against a task-specific reference under the output requirements $C$.
For DAB and PrepBench, we compare generated outputs with ground-truth answers verified during curation.
DAB uses task-specific validators, while PrepBench uses a configurable table comparator that checks required output files and columns, row counts, keys, typed values, and ordering rules.
We set numerical tolerances and normalization rules according to the requirements of each task.
A task passes only when all required outputs satisfy its contract.
For PandasBench, we derive reference outputs by executing the original pandas workflows and use two comparison protocols.
For code transpilation, we compare the recorded outputs of corresponding notebook cells.
For semantic regeneration, we define a capture plan that identifies key intermediate states and final outputs, capture the corresponding artifacts from the pandas and target-backend workflows, and compare them under the specified validation rules.


We collect agent trajectories, generated outputs, and result reports for each run.
These records support the failure analyses reported in the next section.

\section{Experiments \& Findings}
\label{sec:findings}

\subsection{Experimental Setup}
\label{sec:experimental-setup}

\subsubsection{Agents and Models}
We evaluate five models spanning different capability and cost levels. They include three closed-source models (GPT-6 Astra, GPT-6.1 Sol, and GPT-5.5) and two open-weight models (Kimi K3 and GLM-5.3).\footnote{As of Nov 8, 2026, Kimi K3 and GLM-5.3 rank 25th and 24th, respectively, on the arena.ai Agent leaderboard. GLM-5.3 ranks 9th on Terminal-Bench, with all higher-ranked entries using proprietary models.}
Our selection is also constrained by API credit availability; notably, we were unable to obtain credits for Anthropic’s Claude models.
We use two coding-agent harnesses, Codex~\cite{codexApp2026} and OpenCode~\cite{opencodeGitHub}, two harnesses widely used by the community.
We set reasoning effort to \texttt{low} and retain the other default harness settings.

\subsubsection{Execution Environment}
We run the agents and generated programs in isolated Docker environments.
Table~\ref{tab:experimental_setup} summarizes the models, agent harnesses, and execution environments.
The task subsets, backend combinations, and comparison conditions are specified in the following subsections.

\subsubsection{Evaluation Metrics}
Our primary metric is correctness: the proportion of evaluated runs that pass the task-specific output validation.
We distinguish incorrect outputs from failures to produce a completed solution and examine agent trajectories to identify their causes.
For interaction experiments, we additionally analyze whether agents identify missing requirements, ask relevant clarification questions, and incorporate the answers into their implementations.

\begin{table}[!tb]
\centering
\caption{Experimental configuration.}
\label{tab:experimental_setup}
\footnotesize
\setlength{\tabcolsep}{3pt}
\renewcommand{\arraystretch}{1.12}
\begin{tabular*}{\linewidth}{@{\extracolsep{\fill}}lp{0.60\columnwidth}@{}}
\toprule
\rowcolor{black!12}[0pt][0pt]
\multicolumn{2}{@{}l@{}}{\textit{Models}} \\
Closed-source & GPT-6 Astra; GPT-6.1 Sol; GPT-5.5 \\
Open-weight & Kimi K3; GLM-5.3 \\
\midrule
\rowcolor{black!12}[0pt][0pt]
\multicolumn{2}{@{}l@{}}{\textit{Agents}} \\
Harnesses & Codex; OpenCode \\
Reasoning effort & \texttt{low} \\
Execution & Docker; Python 3.11.15 \\
\midrule
\rowcolor{black!12}[0pt][0pt]
\multicolumn{2}{@{}l@{}}{\textit{DataFrame backends}} \\
pandas & 2.3.3 \\
Polars & 1.39.3 \\
PySpark & 4.2.0 \\
Ibis & 12.0.0 (DuckDB 1.5.1) \\
\bottomrule
\end{tabular*}
\end{table}


\definecolor{rqblue}{HTML}{176394}
\definecolor{rqorange}{HTML}{A94700}
\definecolor{rqgreen}{HTML}{1E6F31}
\definecolor{rqshade}{HTML}{2CA02C}
\makeatletter
\subsection{RQ1: Reliability}
This subsection examines the following question:
\textbf{How reliably do coding agents generate DataFrame programs across backends, and how do their failure patterns differ?}

We evaluate 20,400 NL-driven DataFrame generation (NLDG) runs. We use all five models on 104 DAB tasks (6,240 runs) and all but GPT-5.5 on 295 PrepBench tasks (14,160 runs).
Each model-benchmark pair covers three modes (Direct, Clarified, Interactive) and four DataFrame backends. 
Table~\ref{tab:rq1f_accuracy} reports accuracy by model, interaction mode, and DataFrame backend for each benchmark.
We also evaluate 876 Pandas Workflow Migration (PWM) PandasBench code-transpilation runs covering 73 tasks, four models, and three target backends; 576 runs (65.8\%) pass after review. 
We analyze failures using two task-specific taxonomies.
For NL-driven generation, we distinguish agent-side failures (NA) from human-side specification and clarification issues (NH), with definitions in Table~\ref{tab:rq1f_taxonomy} and nine examples in Appendix~\ref{sec:appendix-failure-cases}.
For PWM, Table~\ref{tab:rq1p_taxonomy} defines categories P1--P6 for code transpilation and an additional category, P7, for incomplete, ambiguous, or distorted recovered specifications in semantic regeneration.

\begin{table}[!t]
\definecolor{rqsection}{gray}{0.94}
\centering
\captionsetup{position=top}
\caption{Failure taxonomies for agentic DataFrame programming.}
\label{tab:failure-taxonomies}
\subfloat[NL-driven DataFrame generation (NLDG).\label{tab:rq1f_taxonomy}]{%
\begin{minipage}[t]{\linewidth}
\vspace{0pt}
\footnotesize
\setlength{\tabcolsep}{3pt}
\renewcommand{\arraystretch}{1.12}
\begin{tabular}{@{}p{0.08\linewidth}>{\raggedright\arraybackslash}p{0.32\linewidth}>{\raggedright\arraybackslash}p{\dimexpr0.60\linewidth-12pt\relax}@{}}
\toprule
\textbf{ID} & \textbf{Category} & \textbf{Definition}\\
\midrule
\rowcolor{rqsection}[0pt][0pt]
\multicolumn{3}{@{}l@{}}{\textit{Agent-side failures}}\\[2pt]
NA1 & Task planning & Wrong objective or plan.\\[3pt]
NA2 & Data interpretation & Wrong data selection or interpretation.\\[3pt]
NA3 & Operation errors & Incorrect logic for an operation.\\[3pt]
NA4 & Workflow errors & Incorrect composition of processing steps.\\[3pt]
NA5 & Output delivery & Violates explicit output requirements.\\[3pt]
NA6 & Incomplete solution & Not finished.\\[3pt]
\midrule
\rowcolor{rqsection}[0pt][0pt]
\multicolumn{3}{@{}l@{}}{\textit{Human-side failures}}\\[2pt]
NH1 & Unclear task rules & Missing or ambiguous task rules.\\[3pt]
NH2 & Unclear output rules & Missing or ambiguous output conventions.\\[3pt]
NH3 & Clarification issues & Missing or incorrect clarification.\\[3pt]
\bottomrule
\end{tabular}
\par\smallskip
{\scriptsize\raggedright
Each failed run receives one primary category. NH3 applies only to Interactive mode.\par}
\end{minipage}%
}
\par\medskip
\subfloat[Pandas Workflow Migration (PWM).\label{tab:rq1p_taxonomy}]{%
\begin{minipage}[t]{\linewidth}
\vspace{0pt}
\footnotesize
\setlength{\tabcolsep}{3pt}
\renewcommand{\arraystretch}{1.12}
\begin{tabular}{@{}p{0.08\linewidth}>{\raggedright\arraybackslash}p{0.32\linewidth}>{\raggedright\arraybackslash}p{\dimexpr0.60\linewidth-12pt\relax}@{}}
\toprule
\textbf{ID} & \textbf{Category} & \textbf{Definition}\\
\midrule
P1 & Implicit pandas & Mismatch with pandas defaults.\\[3pt]
P2 & Data interpretation & Wrong data selection or parsing.\\[3pt]
P3 & Operation errors & Incorrect logic for an operation.\\[3pt]
P4 & Workflow errors & Incorrect composition of processing steps.\\[3pt]
P5 & Incomplete solution & Not finished.\\[3pt]
P6 & Materialization errors & Required results remain unevaluated.\\[3pt]
P7 & Unclear task rules & Recovered spec ambiguous, incomplete, or distorted.\\[3pt]
\bottomrule
\end{tabular}
\par\smallskip
{\scriptsize\raggedright
Code transpilation uses P1--P6; semantic regeneration uses P1--P7. Each failed run receives one primary category.\par}
\end{minipage}%
}
\end{table}

\providecommand{\rqOneCell}[3]{\begingroup\setlength{\fboxsep}{0pt}\colorbox[HTML]{#1}{\makebox[\rqOneCellWidth][c]{\rule[-2.5pt]{0pt}{11pt}\textcolor[HTML]{#2}{#3}}}\endgroup}
\newlength{\rqOneLabelWidth}
\newlength{\rqOneCellWidth}
\newlength{\rqOneNAInset}
\newlength{\rqOneNHInset}
\newlength{\rqOneHeaderTextWidth}
\newcommand{\rqOneTableSetup}{%
  \sffamily\fontsize{8}{10}\selectfont
  \setlength{\tabcolsep}{0.8pt}%
  \renewcommand{\arraystretch}{1.17}%
  \setlength{\rqOneLabelWidth}{0.88in}%
  \setlength{\rqOneCellWidth}{\dimexpr(\linewidth-\rqOneLabelWidth-18\tabcolsep)/9\relax}%
  \settowidth{\rqOneHeaderTextWidth}{{\bfseries NA1}}%
  \setlength{\rqOneNAInset}{\dimexpr(\rqOneCellWidth-\rqOneHeaderTextWidth)/2\relax}%
  \settowidth{\rqOneHeaderTextWidth}{{\bfseries NH1}}%
  \setlength{\rqOneNHInset}{\dimexpr(\rqOneCellWidth-\rqOneHeaderTextWidth)/2\relax}%
}
\begin{figure}[!t]
\centering
\captionsetup{position=bottom}
\captionsetup[subfigure]{position=top,font=footnotesize,labelfont=normalfont,textfont=normalfont,captionskip=4pt,farskip=2pt,nearskip=0pt}
\subfloat[Clarified.\label{fig:rq1f_profiles_clarified}]{%
  \begin{minipage}[t]{\columnwidth}
  \vspace{0pt}
\begingroup
\rqOneTableSetup
\begin{tabular}{@{}>{\raggedright\arraybackslash}p{\rqOneLabelWidth}*{9}{>{\centering\arraybackslash}p{\rqOneCellWidth}}@{}}
 & \multicolumn{6}{l}{\hspace*{\rqOneNAInset}\textcolor[HTML]{176394}{\fontsize{7.5}{9}\selectfont NA: Agent-side}} & \multicolumn{3}{l}{\hspace*{\rqOneNHInset}\textcolor[HTML]{A94700}{\fontsize{7.5}{9}\selectfont NH: Human-side}}\\[2pt]
\bfseries DAB & \textcolor[HTML]{176394}{\bfseries NA1} & \textcolor[HTML]{176394}{\bfseries NA2} & \textcolor[HTML]{176394}{\bfseries NA3} & \textcolor[HTML]{176394}{\bfseries NA4} & \textcolor[HTML]{176394}{\bfseries NA5} & \textcolor[HTML]{176394}{\bfseries NA6} & \textcolor[HTML]{A94700}{\bfseries NH1} & \textcolor[HTML]{A94700}{\bfseries NH2} & \textcolor[HTML]{A94700}{\bfseries NH3}\\[2pt]
\arrayrulecolor{black!25}\midrule[.35pt]\arrayrulecolor{black}
GPT-6 Astra & \rqOneCell{EFF6FC}{182329}{0.2} & \rqOneCell{D4E4F4}{182329}{2.9} & \rqOneCell{D9E7F5}{182329}{2.4} & \rqOneCell{F9F9F9}{182329}{0} & \rqOneCell{F9F9F9}{182329}{0} & \rqOneCell{F9F9F9}{182329}{0} & \rqOneCell{F77B28}{182329}{10.3} & \rqOneCell{F9F9F9}{182329}{0} & \rqOneCell{F1F1F1}{777777}{--}\\[1pt]
GPT-6.1 Sol & \rqOneCell{F9F9F9}{182329}{0} & \rqOneCell{DBE9F6}{182329}{2.2} & \rqOneCell{81BADB}{182329}{8.2} & \rqOneCell{F9F9F9}{182329}{0} & \rqOneCell{F9F9F9}{182329}{0} & \rqOneCell{F9F9F9}{182329}{0} & \rqOneCell{FA8331}{182329}{9.9} & \rqOneCell{F9F9F9}{182329}{0} & \rqOneCell{F1F1F1}{777777}{--}\\[1pt]
GPT-5.5 & \rqOneCell{C8DCF0}{182329}{4.1} & \rqOneCell{9FCAE1}{182329}{6.7} & \rqOneCell{3989C1}{182329}{12.3} & \rqOneCell{EAF2FB}{182329}{0.7} & \rqOneCell{F9F9F9}{182329}{0} & \rqOneCell{F9F9F9}{182329}{0} & \rqOneCell{FDA159}{182329}{7.7} & \rqOneCell{F9F9F9}{182329}{0} & \rqOneCell{F1F1F1}{777777}{--}\\[1pt]
Kimi K3 & \rqOneCell{E0ECF8}{182329}{1.7} & \rqOneCell{A3CCE3}{182329}{6.5} & \rqOneCell{2272B6}{FFFFFF}{13.9} & \rqOneCell{EFF6FC}{182329}{0.2} & \rqOneCell{F9F9F9}{182329}{0} & \rqOneCell{6CAED6}{182329}{9.1} & \rqOneCell{FDA45D}{182329}{7.5} & \rqOneCell{F9F9F9}{182329}{0} & \rqOneCell{F1F1F1}{777777}{--}\\[1pt]
GLM-5.3 & \rqOneCell{DEEBF7}{182329}{1.9} & \rqOneCell{71B1D7}{182329}{8.9} & \rqOneCell{5BA3D0}{182329}{10.1} & \rqOneCell{F9F9F9}{182329}{0} & \rqOneCell{E0ECF8}{182329}{1.7} & \rqOneCell{85BCDC}{182329}{7.9} & \rqOneCell{FD9E54}{182329}{7.9} & \rqOneCell{FEECD9}{182329}{1.0} & \rqOneCell{F1F1F1}{777777}{--}\\[1pt]
\addlinespace[3pt]
\multicolumn{10}{@{}l@{}}{\bfseries PrepBench}\\
\arrayrulecolor{black!25}\midrule[.35pt]\arrayrulecolor{black}
GPT-6 Astra & \rqOneCell{F9F9F9}{182329}{0} & \rqOneCell{EDF4FC}{182329}{0.4} & \rqOneCell{E9F2FA}{182329}{0.8} & \rqOneCell{F1F7FD}{182329}{0.1} & \rqOneCell{EDF4FC}{182329}{0.4} & \rqOneCell{F9F9F9}{182329}{0} & \rqOneCell{FEEAD6}{182329}{1.2} & \rqOneCell{FEEBD8}{182329}{1.0} & \rqOneCell{F1F1F1}{777777}{--}\\[1pt]
GPT-6.1 Sol & \rqOneCell{F9F9F9}{182329}{0} & \rqOneCell{ECF4FB}{182329}{0.5} & \rqOneCell{E0ECF8}{182329}{1.7} & \rqOneCell{F0F6FD}{182329}{0.2} & \rqOneCell{F0F6FD}{182329}{0.2} & \rqOneCell{F9F9F9}{182329}{0} & \rqOneCell{FEEDDB}{182329}{0.8} & \rqOneCell{FEE9D3}{182329}{1.4} & \rqOneCell{F1F1F1}{777777}{--}\\[1pt]
Kimi K3 & \rqOneCell{F9F9F9}{182329}{0} & \rqOneCell{D9E8F5}{182329}{2.4} & \rqOneCell{8FC2DE}{182329}{7.5} & \rqOneCell{E3EEF8}{182329}{1.4} & \rqOneCell{DCE9F6}{182329}{2.1} & \rqOneCell{F9F9F9}{182329}{0} & \rqOneCell{FEE9D4}{182329}{1.4} & \rqOneCell{FDD9B4}{182329}{3.3} & \rqOneCell{F1F1F1}{777777}{--}\\[1pt]
GLM-5.3 & \rqOneCell{F1F7FD}{182329}{0.1} & \rqOneCell{D9E7F5}{182329}{2.5} & \rqOneCell{7DB8DA}{182329}{8.3} & \rqOneCell{E3EEF9}{182329}{1.4} & \rqOneCell{D3E4F3}{182329}{3.0} & \rqOneCell{F9F9F9}{182329}{0} & \rqOneCell{FEEDDC}{182329}{0.7} & \rqOneCell{FEDCB9}{182329}{3.1} & \rqOneCell{F1F1F1}{777777}{--}\\[1pt]
\end{tabular}
\endgroup
  \end{minipage}%
}
\par\medskip
\subfloat[Interactive.\label{fig:rq1f_profiles_interactive}]{%
  \begin{minipage}[t]{\columnwidth}
  \vspace{0pt}
\begingroup
\rqOneTableSetup
\begin{tabular}{@{}>{\raggedright\arraybackslash}p{\rqOneLabelWidth}*{9}{>{\centering\arraybackslash}p{\rqOneCellWidth}}@{}}
 & \multicolumn{6}{l}{\hspace*{\rqOneNAInset}\textcolor[HTML]{176394}{\fontsize{7.5}{9}\selectfont NA: Agent-side}} & \multicolumn{3}{l}{\hspace*{\rqOneNHInset}\textcolor[HTML]{A94700}{\fontsize{7.5}{9}\selectfont NH: Human-side}}\\[2pt]
\bfseries DAB & \textcolor[HTML]{176394}{\bfseries NA1} & \textcolor[HTML]{176394}{\bfseries NA2} & \textcolor[HTML]{176394}{\bfseries NA3} & \textcolor[HTML]{176394}{\bfseries NA4} & \textcolor[HTML]{176394}{\bfseries NA5} & \textcolor[HTML]{176394}{\bfseries NA6} & \textcolor[HTML]{A94700}{\bfseries NH1} & \textcolor[HTML]{A94700}{\bfseries NH2} & \textcolor[HTML]{A94700}{\bfseries NH3}\\[2pt]
\arrayrulecolor{black!25}\midrule[.35pt]\arrayrulecolor{black}
GPT-6 Astra & \rqOneCell{F9F9F9}{182329}{0} & \rqOneCell{D6E6F4}{182329}{2.6} & \rqOneCell{C8DCF0}{182329}{4.1} & \rqOneCell{F9F9F9}{182329}{0} & \rqOneCell{EDF4FC}{182329}{0.5} & \rqOneCell{F9F9F9}{182329}{0} & \rqOneCell{C64102}{FFFFFF}{14.9} & \rqOneCell{F9F9F9}{182329}{0} & \rqOneCell{FEE7D1}{182329}{1.7}\\[1pt]
GPT-6.1 Sol & \rqOneCell{F9F9F9}{182329}{0} & \rqOneCell{D4E4F4}{182329}{2.9} & \rqOneCell{57A0CE}{182329}{10.3} & \rqOneCell{F9F9F9}{182329}{0} & \rqOneCell{EFF6FC}{182329}{0.2} & \rqOneCell{EFF6FC}{182329}{0.2} & \rqOneCell{FDC692}{182329}{5.0} & \rqOneCell{F9F9F9}{182329}{0} & \rqOneCell{F57520}{182329}{10.8}\\[1pt]
GPT-5.5 & \rqOneCell{DEEBF7}{182329}{1.9} & \rqOneCell{8ABFDD}{182329}{7.7} & \rqOneCell{115CA5}{FFFFFF}{15.6} & \rqOneCell{E7F1FA}{182329}{1.0} & \rqOneCell{F9F9F9}{182329}{0} & \rqOneCell{F9F9F9}{182329}{0} & \rqOneCell{ED6310}{182329}{12.0} & \rqOneCell{F9F9F9}{182329}{0} & \rqOneCell{FEEDDC}{182329}{0.7}\\[1pt]
Kimi K3 & \rqOneCell{E7F1FA}{182329}{1.0} & \rqOneCell{AACFE5}{182329}{6.0} & \rqOneCell{2575B7}{FFFFFF}{13.7} & \rqOneCell{EDF4FC}{182329}{0.5} & \rqOneCell{F9F9F9}{182329}{0} & \rqOneCell{75B4D8}{182329}{8.7} & \rqOneCell{F77B28}{182329}{10.3} & \rqOneCell{FFF0E2}{182329}{0.2} & \rqOneCell{FFF0E2}{182329}{0.2}\\[1pt]
GLM-5.3 & \rqOneCell{DBE9F6}{182329}{2.2} & \rqOneCell{9FCAE1}{182329}{6.7} & \rqOneCell{4896C8}{182329}{11.3} & \rqOneCell{F9F9F9}{182329}{0} & \rqOneCell{E3EEF8}{182329}{1.4} & \rqOneCell{71B1D7}{182329}{8.9} & \rqOneCell{DE5005}{182329}{13.5} & \rqOneCell{FEEDDC}{182329}{0.7} & \rqOneCell{F9F9F9}{182329}{0}\\[1pt]
\addlinespace[3pt]
\multicolumn{10}{@{}l@{}}{\bfseries PrepBench}\\
\arrayrulecolor{black!25}\midrule[.35pt]\arrayrulecolor{black}
GPT-6 Astra & \rqOneCell{F9F9F9}{182329}{0} & \rqOneCell{F0F6FD}{182329}{0.2} & \rqOneCell{ECF4FB}{182329}{0.5} & \rqOneCell{F1F7FD}{182329}{0.1} & \rqOneCell{F1F7FD}{182329}{0.1} & \rqOneCell{F9F9F9}{182329}{0} & \rqOneCell{FEECDA}{182329}{0.9} & \rqOneCell{FEDEBD}{182329}{2.8} & \rqOneCell{FFEEDE}{182329}{0.5}\\[1pt]
GPT-6.1 Sol & \rqOneCell{F9F9F9}{182329}{0} & \rqOneCell{EEF5FC}{182329}{0.3} & \rqOneCell{EDF4FC}{182329}{0.4} & \rqOneCell{F9F9F9}{182329}{0} & \rqOneCell{F0F6FD}{182329}{0.2} & \rqOneCell{F9F9F9}{182329}{0} & \rqOneCell{FEEDDC}{182329}{0.7} & \rqOneCell{FDD1A3}{182329}{4.2} & \rqOneCell{FEEDDC}{182329}{0.8}\\[1pt]
Kimi K3 & \rqOneCell{ECF4FB}{182329}{0.5} & \rqOneCell{DBE9F6}{182329}{2.2} & \rqOneCell{99C7E0}{182329}{7.0} & \rqOneCell{E5EFF9}{182329}{1.2} & \rqOneCell{DCEAF6}{182329}{2.0} & \rqOneCell{F9F9F9}{182329}{0} & \rqOneCell{FDB06E}{182329}{6.6} & \rqOneCell{F57520}{182329}{10.8} & \rqOneCell{FEECDA}{182329}{0.9}\\[1pt]
GLM-5.3 & \rqOneCell{EEF5FC}{182329}{0.3} & \rqOneCell{D4E4F4}{182329}{2.9} & \rqOneCell{4F9BCB}{182329}{10.8} & \rqOneCell{DFEBF7}{182329}{1.8} & \rqOneCell{C8DCF0}{182329}{4.1} & \rqOneCell{F9F9F9}{182329}{0} & \rqOneCell{F26D17}{182329}{11.4} & \rqOneCell{F67824}{182329}{10.6} & \rqOneCell{FFEFDF}{182329}{0.4}\\[1pt]
\end{tabular}
\endgroup
  \end{minipage}%
}
\caption{Primary failure incidence in Clarified and Interactive modes (\% of all runs). Categories follow Table~\ref{tab:rq1f_taxonomy}. NA: agent-side; NH: human-side. Darker cells indicate higher incidence on a shared 0--16\% scale within each color family.}
\label{fig:rq1f_profiles}
\end{figure}

\begin{table*}[!tb]
\centering\caption{NL-driven DataFrame generation: pass@1 (\%) across information modes and backends. Bold marks the best result per benchmark and column.}
\label{tab:rq1f_accuracy}
{\fontsize{9}{10.7}\selectfont
\setlength{\tabcolsep}{1.65pt}\renewcommand{\arraystretch}{1.08}
\setlength{\aboverulesep}{2pt}\setlength{\belowrulesep}{2.5pt}
\begin{tabular*}{\linewidth}{@{\extracolsep{\fill}}ll*{5}{r}@{\hspace{5pt}}*{5}{r}@{\hspace{5pt}}*{6}{r}@{}}
\toprule
\textbf{Benchmark} & \textbf{Model} & \multicolumn{5}{c}{\textbf{Direct}} & \multicolumn{5}{c}{\textbf{Interactive}} & \multicolumn{6}{c}{\textbf{Clarified}}\\
\cmidrule(lr){3-7}\cmidrule(lr){8-12}\cmidrule(l){13-18}
 & & pd & pl & ibis & ps & Avg. & pd & pl & ibis & ps & Avg. & pd & pl & ibis & ps & Avg. & All 4\\
\midrule
\multirow{5}{*}{\shortstack[l]{\textbf{DAB}\\[-1pt]{\fontsize{8}{9}\selectfont $n=104$}}} & GPT-6 Astra & \textbf{75.0} & \textbf{76.9} & \textbf{78.8} & \textbf{76.0} & \textbf{76.7} & \textbf{77.9} & \textbf{77.9} & \textbf{76.0} & 73.1 & \textbf{76.2} & \textbf{83.7} & \textbf{84.6} & \textbf{84.6} & \textbf{83.7} & \textbf{84.1} & \textbf{80.8}\\
 & GPT-6.1 Sol & 69.2 & 70.2 & 63.5 & 70.2 & 68.3 & 68.3 & 69.2 & 70.2 & \textbf{74.0} & 70.4 & 80.8 & 78.8 & 79.8 & 79.8 & 79.8 & 72.1\\
 & GPT-5.5 & 62.5 & 57.7 & 58.7 & 52.9 & 57.9 & 60.6 & 63.5 & 59.6 & 60.6 & 61.1 & 67.3 & 72.1 & 65.4 & 69.2 & 68.5 & 55.8\\
 & Kimi K3 & 55.8 & 55.8 & 52.9 & 54.8 & 54.8 & 62.5 & 61.5 & 59.6 & 53.8 & 59.4 & 62.5 & 63.5 & 56.7 & 61.5 & 61.1 & 39.4\\
 & GLM-5.3 & 55.8 & 51.0 & 54.8 & 44.2 & 51.4 & 51.9 & 57.7 & 55.8 & 55.8 & 55.3 & 51.9 & 59.6 & 65.4 & 65.4 & 60.6 & 33.7\\
\midrule
\multirow{4}{*}{\shortstack[l]{\textbf{PrepBench}\\[-1pt]{\fontsize{8}{9}\selectfont $n=295$}}} & GPT-6 Astra & \textbf{54.9} & \textbf{55.6} & \textbf{54.9} & \textbf{53.9} & \textbf{54.8} & \textbf{95.6} & \textbf{93.6} & \textbf{94.9} & \textbf{95.6} & \textbf{94.9} & \textbf{96.6} & \textbf{95.3} & \textbf{96.3} & \textbf{95.9} & \textbf{96.0} & \textbf{92.5}\\
 & GPT-6.1 Sol & 53.2 & 55.3 & 53.2 & 52.5 & 53.6 & 93.2 & 92.5 & 93.9 & 93.9 & 93.4 & 95.3 & 94.9 & 95.6 & 94.9 & 95.2 & 89.5\\
 & Kimi K3 & 42.4 & 41.7 & 36.9 & 34.6 & 38.9 & 70.8 & 67.8 & 70.2 & 65.8 & 68.6 & 86.8 & 86.4 & 79.7 & 74.9 & 81.9 & 59.7\\
 & GLM-5.3 & 38.3 & 38.6 & 30.5 & 35.3 & 35.7 & 61.4 & 60.7 & 52.5 & 56.6 & 57.8 & 88.1 & 83.4 & 75.6 & 77.3 & 81.1 & 56.6\\
\bottomrule\end{tabular*}}
\par\vspace{4pt}{\fontsize{8}{9.4}\selectfont\raggedright $n$: tasks number. pd/pl/ibis/ps: pandas/Polars/Ibis/PySpark. Avg.: mean of four backend rates.
All 4: percentage of tasks passed on all four backends. \par}
\end{table*}

\begin{table*}[!tb]
\centering
\caption{PWM on PandasBench: code transpilation and semantic regeneration. Accuracy and failure counts use the same three target backends. Bold marks the highest accuracy within code transpilation.}
\label{tab:rq1_code_accuracy}
{\fontsize{9}{10.7}\selectfont
\setlength{\tabcolsep}{2pt}\renewcommand{\arraystretch}{1.10}
\begin{tabular*}{\linewidth}{@{\extracolsep{\fill}}lrrrrrrrrrrrrr@{}}
\toprule
 & \multicolumn{5}{c}{\textbf{Accuracy (\%)}} & \multicolumn{8}{c}{\textbf{Failed runs (counts)}}\\
\cmidrule(lr){2-6}\cmidrule(l){7-14}
Model & pl & ibis & ps & Avg. & All 3 & P1 & P2 & P3 & P4 & P5 & P6 & P7 & Total\\
\midrule
\rowcolor{black!12}[0pt][0pt]
\multicolumn{14}{@{}l@{}}{\textit{Code transpilation}}\\
GPT-6 Astra & \textbf{94.5} & \textbf{97.3} & \textbf{91.8} & \textbf{94.5} & \textbf{87.7} & 3 & 8 & 1 & 0 & 0 & 0 & -- & 12\\
GPT-6.1 Sol & 83.6 & 84.9 & 86.3 & 84.9 & 68.5 & 4 & 17 & 7 & 0 & 5 & 0 & -- & 33\\
Kimi K3 & 41.1 & 57.5 & 47.9 & 48.9 & 31.5 & 40 & 26 & 24 & 11 & 10 & 1 & -- & 112\\
GLM-5.3 & 42.5 & 34.2 & 27.4 & 34.7 & 12.3 & 34 & 22 & 53 & 13 & 12 & 9 & -- & 143\\
\midrule
\rowcolor{black!12}[0pt][0pt]
\multicolumn{14}{@{}l@{}}{\textit{Semantic regeneration}}\\
GPT-6 Astra & 80.8 & 75.3 & 69.9 & 75.3 & 64.4 & 28 & 11 & 0 & 2 & 0 & 0 & 13 & 54\\
\bottomrule\end{tabular*}}
\par\vspace{4pt}
{\fontsize{8}{9.4}\selectfont\raggedright
Each row covers 73 tasks per target backend (219 runs), all using Codex.
Avg.: mean of the three backend rates. All 3: tasks passing on all three target backends.
P1--P7 follow Table~\ref{tab:rq1p_taxonomy}; each classified failed run has one primary category.
--: category not applicable.
Semantic categories describe reference mismatches, not necessarily agent errors.
The additional pandas semantic control passes 70/73 tasks (95.9\%); all three failures fall under P7.
Results use retained runs after review and, where applicable, asset revisions and reruns; the two modes are not a controlled causal comparison.
\par}
\end{table*}

\takeaway{1.1}{As model capability improves, DataFrame programming shifts from code implementation toward interpreting users' requirements and intent.}

\textbf{Strong models like GPT-6 Astra can solve most workloads with clarified requirements.}
We first examine whether agents can implement workloads when the curated clarified requirements are supplied upfront.
GPT-6 Astra passes 84.1\% of DAB runs and 96.0\% of PrepBench runs, as shown in Table~\ref{tab:rq1f_accuracy}. 

\textbf{The main bottleneck differs across models.}
In Clarified mode, agent-side failures occur in 5.5\% of GPT-6 Astra's DAB runs and 1.8\% of its PrepBench runs. 
By comparison, agent-side failure rates are substantially higher for GPT-5.5, Kimi K3, and GLM-5.3 on DAB (23.8--31.5\%) and for Kimi K3 and GLM-5.3 on PrepBench (13.4--15.2\%).
These models frequently make errors in data selection and interpretation (NA2) and operation implementation (NA3), as shown in Fig.~\ref{fig:rq1f_profiles}(a).
On PrepBench, operation errors account for more than half of the agent-side failures for both Kimi K3 and GLM-5.3 in Clarified mode.
Task~124 illustrates one such error. If any Pok\'emon has a special form, the task requires excluding its entire evolution group.
The pandas programs generated by Kimi K3 and GLM-5.3 removed individual Pok\'emon but left other members of the affected groups in their outputs.
GPT-6.1 Sol and GPT-6 Astra both passed the same task on pandas.
Among GPT-6 Astra's remaining failures, human-side issues account for 65.2\% (43/66) on DAB and 55.3\% (26/47) on PrepBench.
For GPT-6.1 Sol, agent-side and human-side failures occurred in similar numbers on both DAB (43 and 41) and PrepBench (30 and 27).
Thus, unclear specifications account for most of GPT-6 Astra's failures, while implementing the required operations remains a common source of error for Kimi K3 and GLM-5.3.

\textbf{Interaction does not ensure that requirements are fully clarified.}
Figures~\ref{fig:rq1f_profiles}(a) and~\ref{fig:rq1f_profiles}(b) show how failure patterns differ between Clarified and Interactive modes.
On PrepBench, NH failures account for 18.4\% and 22.4\% of Interactive runs for Kimi K3 and GLM-5.3, respectively, compared with 4.7\% and 3.7\% under Clarified requirements.
In Interactive mode, these rates also exceed the corresponding NA rates of 13.0\% and 19.8\%.
For these two models, human-side issues therefore become the larger failure category during interaction, whereas agent-side failures dominate when requirements are clarified upfront.
This suggests that these models may struggle to assess whether the information obtained through interaction sufficiently resolves the task requirements.
The opportunity to ask questions does not ensure that the intended requirements are fully communicated.

\textbf{Precisely specifying DataFrame behavior in natural language is not straightforward.}
The comparison between PWM's semantic regeneration and code transpilation provides a complementary view.
Semantic regeneration uses AI assistance to recover an NL query and context from the source code, then generates DataFrame code from these specifications.
As shown in Table~\ref{tab:rq1_code_accuracy}, GPT-6 Astra is less accurate in semantic regeneration than in code transpilation across the three target backends.
It regenerates most workflows successfully in pandas, but is less accurate on alternative backends.
The two largest failure categories are implicit pandas (P1) and unclear task rules (P7).
Pandas has default behaviors that data analysts often use as established conventions without explicitly specifying them.
Implicit pandas errors (P1) occur when generated code uses an operator with similar semantics but does not preserve all relevant behavior.
For example, a recovered specification asks for flight counts by country and status but does not specify how to represent absent combinations.
The source pandas code uses \texttt{pivot\_table} and leaves absent combinations missing, whereas the generated Polars code uses \texttt{pivot} and returns them as zero.
The source program, together with pandas' execution semantics, provides a concrete behavioral reference, but the recovered NL specification may not explicitly describe these conventions.
Consequently, regenerating the workflow for other backends may produce different behavior and results.
This means NL queries and context should be more precise, particularly on corner cases.

P7 concerns task-specific rules that are missing, ambiguous, or distorted in the recovered specification.
For example, a source workflow maps several color and size labels to shared categories, but its recovered specification instructs the agent to preserve those labels without merging synonyms.
Following this instruction can therefore produce results that differ from the source workflow.
Such mismatches reflect specification errors and should not automatically be attributed to the agent's implementation ability.
Together, P1 and P7 show that recovering specifications requires preserving both pandas conventions and task-specific rules.
As agents become more capable of implementing DataFrame operations, making the intended behavior explicit becomes increasingly important.


\takeaway{1.2}{With clear requirements, differences in DataFrame APIs and semantics pose little obstacle to code generation for the strongest model.}

Prior work highlights the difficulty of migrating pandas workflows to alternative backends with different APIs and semantics~\cite{broihier2025PandasBench,petersohn2020Towards}.
We compare backends under Clarified requirements for NLDG and with the source pandas code supplied for PWM code transpilation. We examine both per-backend accuracy and the proportion of tasks that pass on every target backend.

\textbf{GPT-6 Astra achieves high accuracy across backends.}
In Clarified mode, GPT-6 Astra's accuracy ranges from 83.7--84.6\% on DAB and 95.3--96.6\% on PrepBench (Table~\ref{tab:rq1f_accuracy}).
In PWM code transpilation, it achieves 94.5\%, 97.3\%, and 91.8\% accuracy on Polars, Ibis, and PySpark, respectively (Table~\ref{tab:rq1_code_accuracy}).
Similar per-backend accuracy alone does not mean that the same tasks succeed across backends.
GPT-6 Astra also shows substantial task-level consistency: 80.8\% of DAB tasks and 92.5\% of PrepBench tasks pass on all four backends in Clarified mode.
For PWM code transpilation, 64 of 73 tasks (87.7\%) pass on all three target backends.

\textbf{Less capable models struggle to generate correct code across DataFrame backends.}
In Clarified mode on PrepBench, PySpark accuracy is 11.9 and 10.8 percentage points lower than pandas for Kimi K3 and GLM-5.3, respectively.
Both models also have substantially lower overall and all-backend accuracy in PWM code transpilation under the same Codex harness.
Their failures reveal different limitations: Kimi K3's most frequent category is implicit pandas semantics, whereas GLM-5.3's is operation implementation.
Both also have workflow composition, incomplete solving, and materialization failures (Table~\ref{tab:rq1_code_accuracy}).
These results suggest that backend differences remain a greater obstacle for less capable models.

To examine how backend differences affect execution, Table~\ref{tab:trajectory-three-settings} compares mean recorded trajectory counts in Clarified mode (104 retained runs per model--backend pair on DAB; 295 on PrepBench), including failed runs and calls recorded before timeouts.

\begin{table*}[!t]
\centering
\fontsize{8.2}{10}\selectfont
\setlength{\tabcolsep}{2.5pt}
\renewcommand{\arraystretch}{0.94}
\caption{Mean recorded trajectory counts by backend in Clarified mode.}
\label{tab:trajectory-three-settings}
\begin{tabular*}{\textwidth}{@{\extracolsep{\fill}}clrrrrrrrrrrrr@{}}
\toprule
\multirow{2}{*}[-4pt]{\textbf{Benchmark}} & \multirow{2}{*}[-4pt]{\textbf{Model}} & \multicolumn{3}{c}{\textbf{pandas}} & \multicolumn{3}{c}{\textbf{Polars}} & \multicolumn{3}{c}{\textbf{Ibis}} & \multicolumn{3}{c}{\textbf{PySpark}} \\
\cmidrule(lr){3-5}\cmidrule(lr){6-8}\cmidrule(lr){9-11}\cmidrule(lr){12-14}
 & & \shortstack{\textbf{\#LLM}\\\textbf{calls}} & \shortstack{\textbf{\#Tool}\\\textbf{calls}} & \shortstack{\textbf{\#Python}\\\textbf{execs}} & \shortstack{\textbf{\#LLM}\\\textbf{calls}} & \shortstack{\textbf{\#Tool}\\\textbf{calls}} & \shortstack{\textbf{\#Python}\\\textbf{execs}} & \shortstack{\textbf{\#LLM}\\\textbf{calls}} & \shortstack{\textbf{\#Tool}\\\textbf{calls}} & \shortstack{\textbf{\#Python}\\\textbf{execs}} & \shortstack{\textbf{\#LLM}\\\textbf{calls}} & \shortstack{\textbf{\#Tool}\\\textbf{calls}} & \shortstack{\textbf{\#Python}\\\textbf{execs}} \\
\midrule
\multirow{5}{*}{DAB} & GPT-6 Astra & 8.02 & 7.23 & 5.64 & 7.85 & 7.41 & 5.90 & 9.52 & 8.78 & 7.04 & 12.13 & 9.15 & 5.51 \\
 & GPT-6.1 Sol & 8.84 & 7.69 & 5.77 & 8.62 & 7.88 & 6.05 & 11.06 & 9.76 & 7.80 & 14.62 & 11.40 & 6.56 \\
 & GPT-5.5 & 10.64 & 12.49 & 8.20 & 10.82 & 13.36 & 8.83 & 13.63 & 15.38 & 10.00 & 10.51 & 11.16 & 6.22 \\
 & Kimi K3 & 12.32 & 11.58 & 8.16 & 12.47 & 11.82 & 8.21 & 15.54 & 14.83 & 10.19 & 15.26 & 14.52 & 9.03 \\
 & GLM-5.3 & 17.41 & 17.27 & 12.34 & 20.29 & 20.19 & 13.99 & 23.73 & 23.78 & 16.29 & 19.86 & 19.70 & 12.51 \\
\midrule
\multirow{4}{*}{PrepBench} & GPT-6 Astra & 4.23 & 3.71 & 1.69 & 4.34 & 3.76 & 1.96 & 5.82 & 4.99 & 3.71 & 7.01 & 4.46 & 2.43 \\
 & GPT-6.1 Sol & 4.15 & 3.85 & 1.67 & 4.27 & 4.10 & 2.01 & 5.83 & 5.14 & 3.73 & 7.43 & 4.82 & 2.55 \\
 & Kimi K3 & 5.85 & 6.04 & 1.44 & 6.40 & 6.58 & 1.85 & 12.94 & 13.28 & 5.56 & 7.32 & 7.53 & 2.00 \\
 & GLM-5.3 & 6.53 & 6.80 & 1.73 & 8.35 & 8.56 & 2.65 & 21.95 & 22.33 & 10.27 & 9.61 & 9.89 & 2.91 \\
\bottomrule
\end{tabular*}
\end{table*}

\textbf{Backend choice also changes the agent's execution process.}
The trajectory counts in Table~\ref{tab:trajectory-three-settings} reveal substantial differences in tool use.
On PrepBench, GPT-6 Astra averages 4.99 Ibis tool calls compared with 3.71 pandas calls, a 1.34$\times$ increase.
The corresponding ratios are 1.33$\times$ for GPT-6.1 Sol, 2.20$\times$ for Kimi K3 and 3.28$\times$ for GLM-5.3.
Across the four backends, GPT-6 Astra consistently uses the fewest average tool calls, whereas GLM-5.3 uses more calls than Kimi K3 despite similar aggregate accuracy.
This pattern suggests that GPT-6 Astra is more effective per execution round: it interprets backend-specific APIs and semantics, detects errors, and repairs them with fewer tool interactions.
In Appendix~\ref{sec:appendix-backend-trajectories}, we trace how the four models debugged their Ibis programs on PrepBench task~078, which all four solved on all four backends.

\subsection{RQ2: Human-Agent Interaction}
\label{sec:rq2}
This subsection examines the following question:
\textbf{How does multi-turn interaction affect agents' ability to solve tasks with unclear requirements, and how can users communicate these requirements more effectively?}

Our NLDG's Interactive mode simulates a real-world scenario: the user provides the agent with the dataset and initial query and the agent can ask follow-up questions to clarify unclear requirements.
Compared with Clarified mode, which provides the full context upfront, Interactive mode yields lower average accuracy across backends for every evaluated model--benchmark pair, as shown in Table~\ref{tab:rq1f_accuracy}.

We further conduct two sets of experiments. 
The first compares Direct, Interactive, and Clarified modes on DAB and PrepBench to examine the gains and regressions associated with interaction. 
The second uses a subset of DAB tasks to examine how agents handle missing business rules.
For each task, we identify two rules that affect the correct answer and compare three conditions: providing both rules, omitting one, and omitting both.
We then test whether allowing agents to ask clarification questions helps them recover the missing information.
We also test whether a reusable agent skill for clarification helps agents ask better questions and resolve unclear requirements.

\takeaway{2.1}{User clarification can help agents resolve unclear requirements, but imprecise replies can hurt performance, particularly for strong models.}

Clarification is generally expected to help agents by providing additional context and resolving unclear requirements. Our results largely support this expectation, but also show cases where clarification constrains the agent rather than helping it complete the task.

\newtcolorbox{rqTwoCase}[1]{colback=black!2,colframe=black!35,
  colbacktitle=black!18,coltitle=black,fonttitle=\bfseries\fontsize{8.4}{10}\selectfont,
  title=#1,arc=1mm,boxrule=.4pt,left=1.3mm,right=1.3mm,top=1mm,bottom=1mm,
  before skip=5pt,after skip=5pt,fontupper=\fontsize{8.3}{10}\selectfont}
\newcommand{\rqTwoCaseUnit}[2]{\par\vspace{1.7pt}\noindent\textbf{#1:} #2}
\newcommand{\rqTwoFlowArrow}{\par\vspace{-1pt}\centerline{$\downarrow$}\vspace{-2pt}}
\newcommand{\rqTwoDivider}{\par\vspace{3pt}\hrule\vspace{3pt}}

We compare Direct, Interactive, and Clarified on the same tasks and backends, then inspect selected trajectories to explain improvements and regressions.
Interaction helps GPT-6 Astra on PrepBench but provides no net gain on DAB.
Compared with Direct mode, Interactive mode lowers GPT-6 Astra's pass@1 from 76.7\% to 76.2\% on DAB, but raises it from 54.8\% to 94.9\% on PrepBench, close to the 96.0\% achieved in Clarified mode. 
This contrast shows that interaction does not consistently improve accuracy, contrary to the expectation that clarification helps.
To compare the effects of interaction across models and benchmarks, we define the relative net interaction gain $G_{\mathrm{rel}}$ in Eq.~\ref{eq:rq2_relative_gain}.
Let $p_D$, $p_I$, and $p_C$ denote the pass@1 rates in Direct, Interactive, and Clarified modes, respectively.
The metric normalizes the gain from interaction by the gain from providing clarification upfront:
\begin{equation}\label{eq:rq2_relative_gain}
G_{\mathrm{rel}}=\frac{p_I-p_D}{p_C-p_D},\qquad p_C>p_D.
\end{equation}

\begin{table}[!tb]
\centering
\caption{Relative net interaction gain ($G_{\mathrm{rel}}$, \%).}
\label{tab:rq2_relative_gain_compact}
\small\setlength{\tabcolsep}{10pt}
\begin{tabular}{@{}lrr@{}}
\toprule Model & DAB & PrepBench \\
\midrule GPT-6 Astra & \textcolor{red}{$-6.5$} & $97.3$ \\
GPT-6.1 Sol & $18.8$ & $95.7$ \\
Kimi K3 & $73.1$ & $69.1$ \\
GLM-5.3 & $42.1$ & $48.7$ \\
\bottomrule
\end{tabular}
\par\smallskip
{\footnotesize Negative -6.5 in red indicate lower accuracy in Interactive than Direct mode.\par}
\end{table}

Using Eq.~\ref{eq:rq2_relative_gain}, we compute the relative net interaction gains reported in Table~\ref{tab:rq2_relative_gain_compact}.
In Table~\ref{tab:rq2_relative_gain_compact}, GPT-6 Astra's negative value on DAB ($-6.5\%$) indicates lower accuracy in Interactive than in Direct mode, whereas positive values indicate improved accuracy.
Compared with Direct mode, GPT-6 Astra passes 43 previously failed task--backend pairs but fails 45 previously passed pairs on DAB.
On PrepBench, 477 pairs change from failure to success, while only four change from success to failure.
We illustrate how clarification can help or hinder task completion with two examples here and four additional pairs of independent Direct and Interactive runs in Appendix~\ref{sec:appendix-interaction-cases}.

\begin{figure}[t]
  \centering
  \includegraphics[width=\columnwidth]{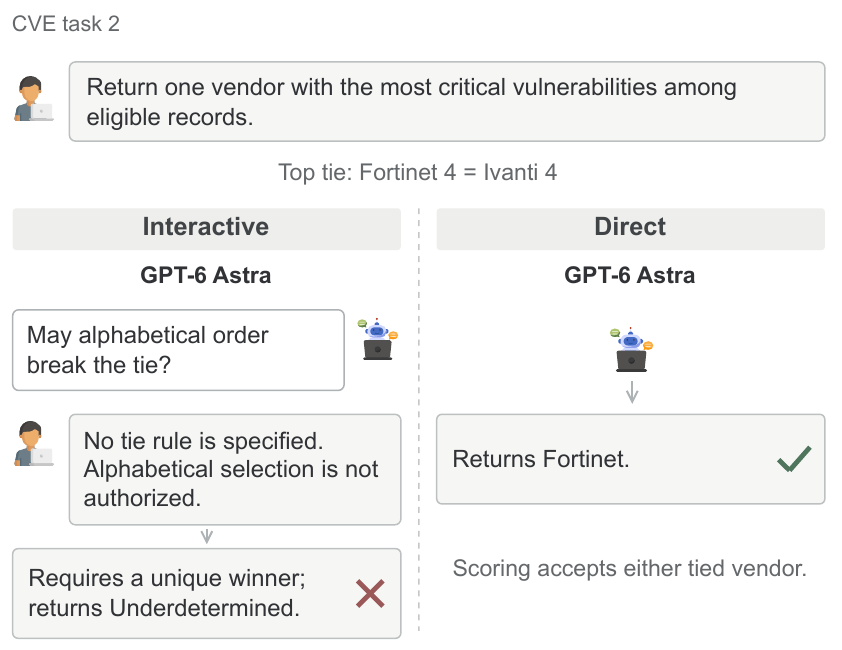}
  \caption{Case A: An imprecise clarification reply prevents GPT-6 Astra from returning an otherwise valid result.}
  \label{fig:rq2_example_a}
\end{figure}

\textbf{Imprecise replies can harm strong models on tasks they can otherwise solve independently.}
In some cases, strong models such as GPT-6 Astra can explore the data and identify valid solutions without clarification, but imprecise user replies may confuse models and disrupt otherwise successful analyses.
In Case~A (Fig.~\ref{fig:rq2_example_a}), GPT-6 Astra has already computed two candidates tied for first place.
Although the user replies that no tie-breaking is needed, the agent still insists on identifying a unique winner.
It therefore fails to return an answer, even though the evaluator accepts either tied candidate.
In Direct mode, the same model solves the task independently and returns a valid answer without clarification.

\begin{figure}[t]
  \centering
  \includegraphics[width=\columnwidth]{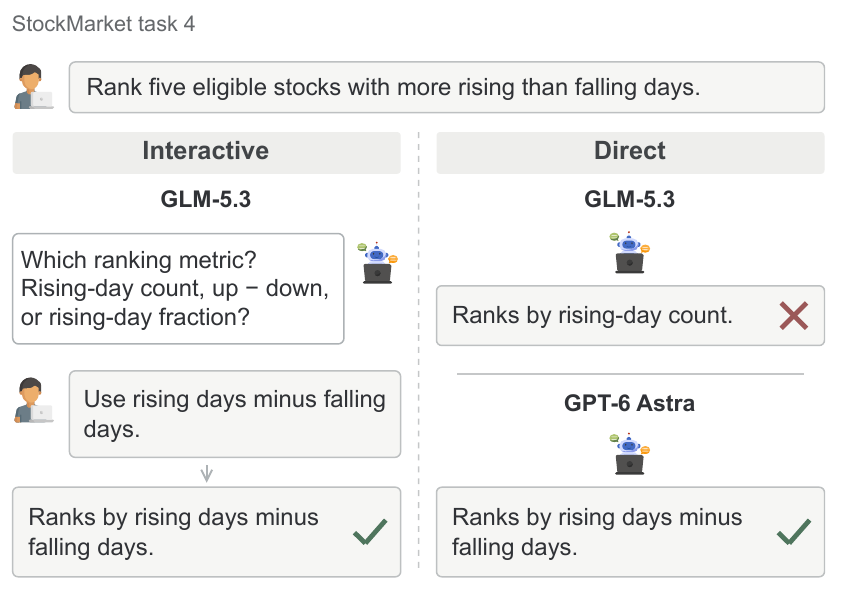}
  \caption{Case B: Clarification helps GLM-5.3 use the intended ranking metric, which GPT-6 Astra already identifies without clarification.}
  \label{fig:rq2_example_b}
\end{figure}

\textbf{Interaction can help less capable models such as Kimi K3 and GLM-5.3 resolve choices that GPT-6 Astra and GPT-6.1 Sol can identify and address without clarification.}
In Case~B (Fig.~\ref{fig:rq2_example_b}), GLM-5.3 initially ranks stocks using the wrong metric.
The human-side clarification specifies the intended metric, which its Interactive program implements correctly.
GPT-6 Astra and GPT-6.1 Sol already use this metric in Direct mode.

\textbf{Clarification helps when the task requires information that cannot be inferred from the data alone.}
Of GPT-6 Astra's 477 Direct-fail/Interactive-pass pairs on PrepBench, 466 (97.7\%) have Direct failures attributed to unclear task rules or output requirements (NH1 or NH2).
The corresponding numbers are 463 of 477 pairs (97.1\%) for GPT-6.1 Sol, 296 of 394 (75.1\%) for Kimi K3, and 223 of 328 (68.0\%) for GLM-5.3.
This suggests that clarification mainly helps by supplying missing requirements in these cases.
For example, weekday labels alone do not identify the reporting weeks needed to convert contact records into calendar dates.

The illustrated exchanges are excerpted and paraphrased; modes are independent runs, and the human avatar denotes the simulated user. These examples illustrate how clarification can help or hinder agents. Its effects may depend on the tasks and the information exchanged during human--agent interaction.

\takeaway{2.2}{Clarification skills help weaker models, while stronger models may already possess these capabilities.}

Based on the observed failure patterns, we develop a reusable agent skill to guide clarification. It provides general instructions on when to ask questions, what to clarify, and how to use the replies, rather than task-specific answers.

\begin{rqTwoCase}{Clarification skill: selected instructions}
\rqTwoCaseUnit{When to ask}{Inspect the available data first. If multiple reasonable interpretations remain and could change the answer, ask before making decisions that depend on them.}
\rqTwoCaseUnit{What to ask}{Check unresolved rules such as metric definitions, aggregation weights, missing-value treatment, and ranking ties. Ask focused questions using neutral options.}
\rqTwoCaseUnit{How to use replies}{Check whether each reply resolves the question. Implement confirmed rules and verify that the final result follows them. Do not treat ``already asked'' as ``resolved.''}
\rqTwoDivider
\textit{Appendix~\ref{sec:appendix-clarification-guidance} describes the skill and the clarification tool protocol.}
\end{rqTwoCase}

We then use a controlled 15-task DAB subset to examine whether this skill helps agents identify and resolve missing business rules.
We identify two answer-changing business rules, $R_1$ and $R_2$, for each task. 
We define six experimental conditions in Table~\ref{tab:rq2_conditions}. They vary rule visibility, clarification permission, and skill guidance while keeping other settings fixed. 
We first compare three conditions with different amounts of information: F provides both rules, S omits $R_1$ but provides $R_2$, and M omits both rules.
Comparing M with A1 tests whether allowing clarification helps when both rules are missing.
Comparing A1 with A2 tests whether adding the clarification skill improves performance.
Comparing F with A3 tests whether interaction helps when both rules are already supplied.
We do not use A2 versus A3 to assess the skill: A2 omits both rules and provides the skill, whereas A3 supplies both rules without the skill.

\begin{table}[!tb]
\centering
\caption{Clarification-guidance conditions. Checkmarks indicate that a rule is supplied or a feature is enabled, not answer correctness. The Ask column indicates whether clarification questions are allowed. The Guidance skill column indicates whether the clarification skill is provided.}
\label{tab:rq2_conditions}
{\footnotesize\setlength{\tabcolsep}{2.5pt}\renewcommand{\arraystretch}{1.1}
\definecolor{rq2yes}{HTML}{009E73}\definecolor{rq2no}{HTML}{D55E00}
\newcommand{\rqTwoYes}{\textcolor{rq2yes}{$\checkmark$}}\newcommand{\rqTwoNo}{\textcolor{rq2no}{$\times$}}
\begin{tabular}{@{}llcccc@{}}
\toprule
ID & Description & \shortstack{$R_1$\\given} & \shortstack{$R_2$\\given} & Ask & \shortstack{Guidance\\skill}\\
\midrule
\textbf{F} & Both rules given & \rqTwoYes & \rqTwoYes & \rqTwoNo & \rqTwoNo\\
\textbf{S} & One rule omitted & \rqTwoNo & \rqTwoYes & \rqTwoNo & \rqTwoNo\\
\textbf{M} & Both rules omitted & \rqTwoNo & \rqTwoNo & \rqTwoNo & \rqTwoNo\\
\textbf{A1} & Clarification & \rqTwoNo & \rqTwoNo & \rqTwoYes & \rqTwoNo\\
\textbf{A2} & Guided clarification & \rqTwoNo & \rqTwoNo & \rqTwoYes & \rqTwoYes\\
\textbf{A3} & F + clarification & \rqTwoYes & \rqTwoYes & \rqTwoYes & \rqTwoNo\\
\bottomrule
\end{tabular}}
\end{table}

A2 adds the clarification skill, which covers ten checks, including scope, formulas, weights, and time windows, and provides guidelines for asking questions and executing the task. 
It neither supplies the omitted rule values nor dynamically retrieves skills. A1 and A2 use the same prereviewed rule base: the service returns authorized requirements but does not inspect data, calculate answers, or write code. A1/A2/A3 allow at most three calls, ten question strings per call, and 25 semantic questions overall. All conditions are evaluated against both target rules; a failure when rules are omitted may reflect a different reasonable interpretation rather than an implementation error.
The design comprises $15$ tasks $\times$ $2$ models $\times$ $4$ backends $\times$ $6$ conditions: 720 records, with 60 per model--condition group. 
Comparisons pair the same task, model, and backend. 

\begin{figure*}[!tb]
\centering
\includegraphics[width=\linewidth]{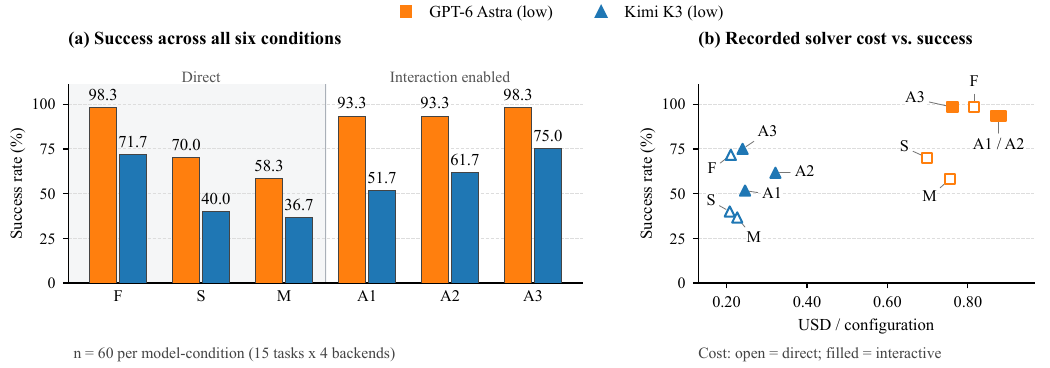}
\caption{Pass rates and mean recorded agent cost across the six conditions in Table~\ref{tab:rq2_conditions}; 60 configurations per bar. In the cost panel, hollow markers denote direct execution and filled markers denote clarification-enabled conditions; GPT-6 Astra's A1/A2 points nearly overlap. Costs include recorded solver usage before timeouts, excluding the clarification router and unselected attempts.}
\label{rq2:overall}
\end{figure*}

\textbf{Clarification recovers much of the accuracy lost to missing rules.}
As shown in Fig.~\ref{rq2:overall}, omitting both rules reduces the number of successful runs from 59 to 35 out of 60 for GPT-6 Astra, and from 43 to 22 for Kimi K3.
Allowing clarification increases these counts to 56 and 31, respectively.
When both rules are already supplied (F versus A3), allowing clarification provides little additional benefit: the number of successful runs remains unchanged for GPT-6 Astra and increases by only two for Kimi K3.
Thus, interaction is more useful when necessary requirements are missing than when they are already explicit.

\textbf{The clarification skill improves less capable models such as Kimi K3 but provides no additional accuracy gain for a strong model such as GPT-6 Astra.}
We assess the skill by comparing A1 with A2 defined in Table~\ref{tab:rq2_conditions}.
GPT-6 Astra passes the same 56 of 60 configurations in both conditions.
Kimi K3 improves from 31 to 37 passes, a gain of 10.0 percentage points.
This result indicates that GPT-6 Astra already possesses some of the capabilities described by the skill.
However, the benefit for Kimi K3 is uneven: nine configurations improve and three regress.
Of the nine improvements, eight correct previously completed but incorrect answers, while one recovers a timeout.

\textbf{The skill increases agent cost for weaker models.}
To assess the cost of the clarification skill, we use the cost per correct result, $C_{\mathrm{correct}}$: total spending on all runs, including failures, divided by the number of correct results. For $n$ runs, let $c_i$ be the agent cost of run $i$. Then
\begin{equation}
C_{\mathrm{correct}}=\frac{\sum_{i=1}^{n}c_i}{\sum_{i=1}^{n}s_i},\quad
s_i=\begin{cases}
1, & \text{if run } i \text{ is correct}, \\
0, & \text{otherwise}.
\end{cases}
\label{eq:rq1f_cost}
\end{equation}
For Kimi K3, the mean cost per run increases from \$0.246 to \$0.322.
The cost per correct result also increases, from \$0.477 to \$0.522 (Eq.~\ref{eq:rq1f_cost}), despite the additional successful runs.
For GPT-6 Astra, the mean cost increases slightly from \$0.870 to \$0.883, with no accuracy gain.
Using the skill adds substantially more agent cost for Kimi K3 than for GPT-6 Astra, suggesting that the weaker model requires more additional effort to follow the guidance.

\subsection{RQ3: Practical Trade-offs}
This subsection examines the following question:
\textbf{How do model choices affect accuracy--cost trade-offs across workloads, and how much does the agent harness affect accuracy?}

We record input, cached-input, and output tokens for each run and calculate the agent's task-solving cost using LLM API prices as of November 26, 2026.
Together with pass rates, these costs allow us to analyze accuracy--cost trade-offs.
We also examine the effect of the agent harness by comparing Codex, OpenCode, and Claude Code using the same models.

\begin{figure*}[!tb]
\centering
\includegraphics[width=\linewidth]{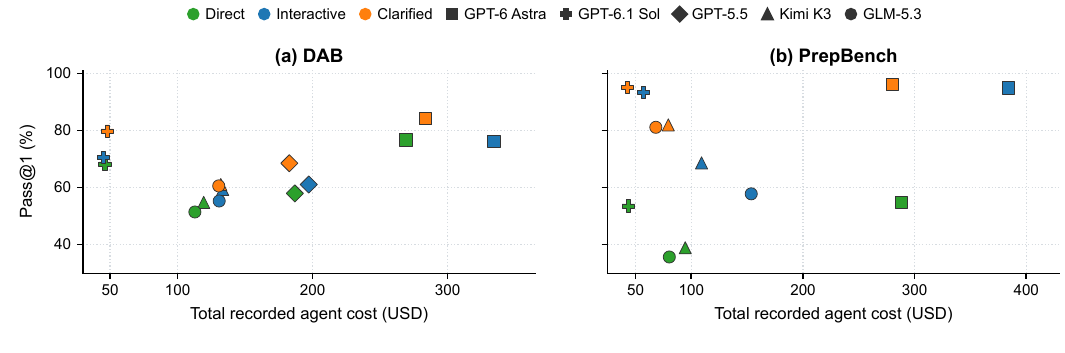}
\caption{Pass@1 versus total recorded agent cost over four backends (416 task--backend runs per configuration on DAB; 1,180 on PrepBench). Colors indicate interaction modes and marker shapes identify models. Information availability differs across modes. Costs include retained failures but exclude simulator calls and human requirement preparation.}
\label{fig:rq3_pareto_overview}
\end{figure*}

\begin{figure*}[!tb]
\centering
\includegraphics[width=\linewidth]{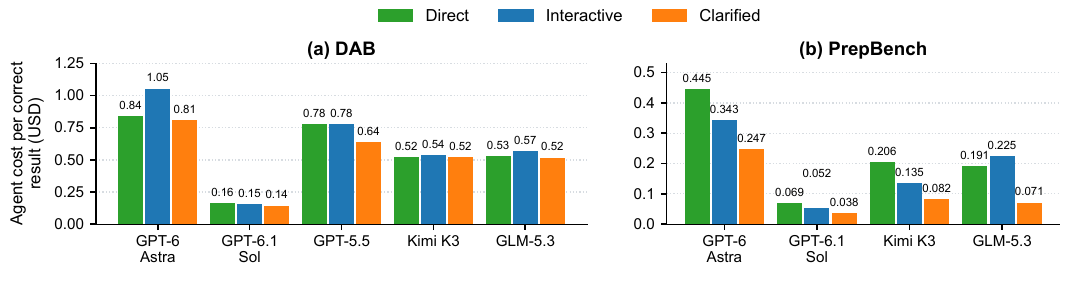}
\caption{Amortized recorded agent cost per correct result (Eq.~\ref{eq:rq1f_cost}): total cost of retained runs, including failures, divided by the number of passing runs. The two panels use different vertical scales. Simulator calls and human requirement-preparation costs are excluded.}
\label{fig:rq3_correct_cost_bar}
\end{figure*}

\takeaway{3.1}{On more challenging workloads, strong models achieve larger accuracy gains at a smaller relative increase in cost.}

Under Clarified requirements, GPT-6.1 Sol outperforms both Kimi K3 and GLM-5.3 by about 19 percentage points on DAB and 13--14 percentage points on PrepBench (Table~\ref{tab:rq1f_accuracy}), while also costing less per correct result on both benchmarks (Fig.~\ref{fig:rq3_correct_cost_bar}). As open-weight models, Kimi K3 and GLM-5.3 remain relevant for local deployment. For API models, Sol thus establishes a highly competitive low-cost baseline, while GPT-6 Astra defines the upper bound of accuracy (Fig.~\ref{fig:rq3_pareto_overview}). We therefore examine the cost of upgrading from Sol to Astra.

\textbf{Reaching the performance frontier set by top models comes at a steep premium.} On DAB, switching from Sol to Astra raises Pass@1 from 79.8\% to 84.1\%, a gain of 4.33 percentage points, while the cost per correct result (Eq.~\ref{eq:rq1f_cost}) rises from \$0.144 to \$0.811. On PrepBench, where Sol already passes 95.2\% of runs, Astra reaches 96.0\%, a gain of just 0.85 percentage points. Despite this smaller gain, Astra's cost per correct result is 6.53 times that of Sol on PrepBench (\$0.247 versus \$0.038), compared with 5.61 times on DAB (Fig.~\ref{fig:rq3_correct_cost_bar}).

\textbf{On easier workloads, the stronger model's cost premium is harder to justify.} Switching to Astra adds nearly the same amount to the total agent cost on the two benchmarks. On DAB, the extra \$235.80 raises the number of passes from 332 to 350 across 416 runs. On PrepBench, the extra \$237.51 raises it from 1,123 to 1,133 across 1,180 runs. Dividing the additional cost by the net gains of 18 and 10 passes, respectively, gives \textbf{\$13.10 per additional pass on DAB and \$23.75 on PrepBench}. Although individual runs cost less on PrepBench, each net additional pass costs 81\% more there than on DAB.


\takeaway{3.2}{For the same model, aggregate accuracy differs little across Codex, OpenCode, and Claude Code.}

We compare Codex, OpenCode, and Claude Code using GLM-5.3 and Kimi K3 on DAB (30 workloads per model), and GPT-6 Astra and GPT-6.1 Sol on PrepBench (50 workloads per model).
Each workload is evaluated in three interaction modes (Direct, Interactive, and Clarified) on four backends, yielding 360 configurations per DAB model and 600 per PrepBench model. In total, the comparison includes 1,920 matched configurations and 5,760 scored runs across the three harnesses. 

\textbf{Aggregate accuracy changes little with the harness.}
The gap between the highest and lowest harness pass rates ranges from 1.50 to 2.78 percentage points on these matched samples (Table~\ref{tab:rq3_harness_matched}). 
\begin{table}[!t]
\centering
\caption{Matched harness comparison: accuracy and failure incidence.}
\label{tab:rq3_harness_matched}
\begingroup
\fontsize{8}{9.4}\selectfont
\setlength{\tabcolsep}{2pt}
\renewcommand{\arraystretch}{1.15}
\begin{tabular*}{\linewidth}{@{\extracolsep{\fill}}llrrrrr@{}}
\toprule
\textbf{Benchmark} & \textbf{Harness} & \textbf{Pass@1} & \textbf{NA} & \textbf{NH} & $\Delta$ & \textbf{Disagreement (\%)} \\
\midrule
\rowcolor{black!12}[0pt][0pt]
\multicolumn{7}{@{}l@{}}{\textit{GLM-5.3}} \\
\multirow{3}{*}{DAB} & Codex & 55.00 & 33.3 & 11.7 & \multirow{3}{*}{2.78} & \multirow{3}{*}{38.06} \\
 & OpenCode & 56.39 & 33.6 & 10.0 &  &  \\
 & Claude Code & 53.61 & 36.1 & 10.3 &  &  \\
\midrule
\rowcolor{black!12}[0pt][0pt]
\multicolumn{7}{@{}l@{}}{\textit{Kimi K3}} \\
\multirow{3}{*}{DAB} & Codex & 56.67 & 35.0 & 8.3 & \multirow{3}{*}{1.67} & \multirow{3}{*}{38.06} \\
 & OpenCode & 56.94 & 32.8 & 10.3 &  &  \\
 & Claude Code & 58.33 & 33.3 & 8.3 &  &  \\
\midrule
\rowcolor{black!12}[0pt][0pt]
\multicolumn{7}{@{}l@{}}{\textit{GPT-6 Astra}} \\
\multirow{3}{*}{PrepBench} & Codex & 80.83 & 0.8 & 18.3 & \multirow{3}{*}{2.33} & \multirow{3}{*}{7.67} \\
 & OpenCode & 81.00 & 0.8 & 18.2 &  &  \\
 & Claude Code & 83.17 & 1.0 & 15.5 &  &  \\
\midrule
\rowcolor{black!12}[0pt][0pt]
\multicolumn{7}{@{}l@{}}{\textit{GPT-6.1 Sol}} \\
\multirow{3}{*}{PrepBench} & Codex & 80.00 & 2.0 & 17.5 & \multirow{3}{*}{1.50} & \multirow{3}{*}{10.67} \\
 & OpenCode & 78.83 & 2.8 & 17.7 &  &  \\
 & Claude Code & 80.33 & 2.0 & 16.8 &  &  \\
\bottomrule
\end{tabular*}
\par\vspace{3pt}
\raggedright\scriptsize
$\Delta$ is the range of harness pass rates (percentage points). Disagreement is the percentage of matched configurations with both passing and failing outcomes across harnesses.
\par
\endgroup
\end{table}

\textbf{Similar totals can conceal different task outcomes.}
On DAB, the three harnesses disagree on 38.06\% of matched configurations for both GLM-5.3 and Kimi K3. On PrepBench, they disagree on 7.67\% for GPT-6 Astra and 10.67\% for GPT-6.1 Sol.

\textbf{The dominant failure category is stable across harnesses.}
We further classify failures using the taxonomy in Table~\ref{tab:rq1f_taxonomy}.
The dominant failure category remains unchanged across harnesses: agent-side failures (NA) dominate for GLM-5.3 and Kimi K3 on DAB, while human-side issues (NH) dominate for GPT-6 Astra and GPT-6.1 Sol on PrepBench.
Although the proportions vary slightly, switching harnesses does not substantially change aggregate accuracy or the dominant source of failure in these comparisons.

Our comparison is limited to three mature, publicly available coding-agent harnesses and does not include a simple ReAct-style agent loop~\cite{yao2023ReAct}. 
We focus on ready-to-use harnesses to reflect practical use, as many users adopt existing agent harnesses rather than implement their own. 
The small accuracy gaps observed here should therefore not be generalized to all agent designs.

\section{Related Work}
\label{sec:related-work}

\noindent\textbf{DataFrame systems and workloads.}
DataFrames are widely used for data analysis and preparation~\cite{petersohn2020Towards,abdikhan2026PandasCorpus}.
Research improves their scalability through parallel and distributed execution~\cite{petersohn2021Flexible,rocklin2015Dask,lu2024Xorbits}, alternative interfaces and execution models~\cite{armbrust2015Spark,polarsDocs,ibisDocs}, and program rewriting~\cite{baziotis2024Dias}.
PandasBench evaluates pandas API compatibility and execution performance on Kaggle workflows~\cite{broihier2025PandasBench}, while PandasCorpus characterizes real-world pandas usage~\cite{abdikhan2026PandasCorpus}.

\noindent\textbf{LLMs for data analysis.}
Prior work studies natural-language access to data through text-to-SQL~\cite{li2024CodeS,pourreza2025chasesql}, with benchmarks covering database-grounded questions and enterprise workflows~\cite{li2023Can,lei2025Spider}.
ReAcTable combines reasoning and code execution for table question answering~\cite{zhang2024ReAcTable}.
Other benchmarks evaluate data-science code generation, data-analysis agents, and machine-learning engineering~\cite{lai2023DS1000,hu2024InfiAgentDABench,chan2025mlebench}.
ELT-Bench evaluates agents on building end-to-end extract-load-transform pipelines~\cite{jin2025ELTBench}.
DAB focuses on enterprise-inspired analysis involving heterogeneous data and domain knowledge~\cite{ma2026DataAgentBench}.
PrepBench evaluates data preparation and interactive clarification of ambiguous requirements~\cite{xu2026PrepBench}.
Using curated DAB and PrepBench workloads, we extend evaluation to multiple DataFrame backends, examining requirement clarification and implementation correctness.

\noindent\textbf{Coding agents and program migration.}
Coding-agent research evaluates software issue resolution~\cite{jimenez2024swebench}, program reconstruction from behavioral specifications~\cite{yang2026ProgramBench}, and language migration such as C-to-Rust transpilation~\cite{valenzuela2026Rust,farrukh2026SafeTrans}.
Our study examines migration across DataFrame systems, where generated programs must preserve analytical outputs despite differences in APIs and execution semantics.

\section{Conclusion}
\label{sec:conclusion}

We presented dfArena, a reusable evaluation framework with curated and verified workloads for agentic DataFrame programming.
Through extensive experiments across DataFrame backends, models, and agent harnesses, we systematically examined correctness, human--agent interaction, and cost.
Our analysis identifies the capabilities and limitations of current coding agents in DataFrame programming.
These findings inform how practitioners use DataFrame agents and where model developers can improve their capabilities.
We release the framework, workloads, results, and agent trajectories to support further research.

\section*{Acknowledgments}

\noindent\textbf{Disclosure of AI use.}
In this paper, we used OpenAI Codex with GPT-6 Astra to assist with drafting and organizing text.
Codex assisted with workload curation, including screening, adaptation, verification.
Our experiments evaluate coding agents and LLMs, including OpenCode paired with GPT-5.5, Kimi K3, and GLM-5.3 models.
The authors are responsible for the correctness, originality, and interpretation of all content and experimental results.


\bibliographystyle{IEEEtran}
\bibliography{references}

@String{Computing = "Computing" }

@String{Computer = "{IEEE} Computer" }

@String{Springer = "Springer-Verlag" }

@inproceedings{pourreza2025chasesql,
  title={{CHASE}-{SQL}: Multi-Path Reasoning and Preference Optimized Candidate Selection in Text-to-{SQL}},
  author={Mohammadreza Pourreza and Hailong Li and Ruoxi Sun and Yeounoh Chung and Shayan Talaei and Gaurav Tarlok Kakkar and Yu Gan and Amin Saberi and Fatma Ozcan and Sercan O Arik},
  booktitle={The Thirteenth International Conference on Learning Representations},
  year={2025},
  url={https://openreview.net/forum?id=CvGqMD5OtX}
}

@article{lu2025Decentralized,
  title = {Decentralized {{Actor Scheduling}} and {{Reference-Based Storage}} in {{Xorbits}}: {{A Native Scalable Data Science Engine}}},
  shorttitle = {Decentralized {{Actor Scheduling}} and {{Reference-Based Storage}} in {{Xorbits}}},
  author = {Lu, Weizheng and Hui, Chao and Wang, Yunhai and Zhang, Feng and Chen, Yueguo and Liu, Bao and Li, Chengjie and Wu, Zhaoxin and Qin, Xuye},
  year = {2025},
  date = {2025-05},
  journal = {Proceedings of the VLDB Endowment},
  shortjournal = {Proc. VLDB Endow.},
  volume = {18},
  number = {9},
  pages = {2955--2963},
  issn = {2150-8097},
  doi = {10.14778/3746405.3746420},
  url = {https://dl.acm.org/doi/10.14778/3746405.3746420},
  urldate = {2026-04-18},
  langid = {english}
}

@inproceedings{hu2024InfiAgentDABench,
  title = {{{InfiAgent-DABench}}: {{Evaluating}} Agents on Data Analysis Tasks},
  booktitle = {Proceedings of the 41st International Conference on Machine Learning},
  author = {Hu, Xueyu and Zhao, Ziyu and Wei, Shuang and Chai, Ziwei and Ma, Qianli and Wang, Guoyin and Wang, Xuwu and Su, Jing and Xu, Jingjing and Zhu, Ming and Cheng, Yao and Yuan, Jianbo and Li, Jiwei and Kuang, Kun and Yang, Yang and Yang, Hongxia and Wu, Fei},
  year = {2024},
  date = {2024-07-21/2024-07-27},
  series = {Proceedings of Machine Learning Research},
  volume = {235},
  pages = {19544--19572},
  publisher = {PMLR},
  url = {https://proceedings.mlr.press/v235/hu24s.html}
}

@article{petersohn2020Towards,
  author = {Petersohn, Devin and Macke, Stephen and Xin, Doris and Ma, William and Lee, Doris and Mo, Xiangxi and Gonzalez, Joseph E. and Hellerstein, Joseph M. and Joseph, Anthony D. and Parameswaran, Aditya G.},
  title = {Towards Scalable Dataframe Systems},
  year = {2020},
  issue_date = {August 2020},
  publisher = {VLDB Endowment},
  volume = {13},
  number = {12},
  issn = {2150-8097},
  url = {https://doi.org/10.14778/3407790.3407807},
  doi = {10.14778/3407790.3407807},
  journal = {Proceedings of the VLDB Endowment},
  month = aug,
  pages = {2033--2046}
}

@inproceedings{rule2018Exploration,
  title = {Exploration and Explanation in Computational Notebooks},
  booktitle = {Proceedings of the 2018 {{CHI}} Conference on Human Factors in Computing Systems},
  author = {Rule, Adam and Tabard, Aurélien and Hollan, James D.},
  year = {2018},
  series = {CHI'18},
  pages = {1--12},
  publisher = {Association for Computing Machinery},
  address = {Montreal, QC, Canada},
  doi = {10.1145/3173574.3173606},
  url = {https://doi.org/10.1145/3173574.3173606},
  isbn = {978-1-4503-5620-6}
}

@inproceedings{yan2020AutoSuggest,
  title = {Auto-{{Suggest}}: {{Learning-to-Recommend Data Preparation Steps Using Data Science Notebooks}}},
  shorttitle = {Auto-{{Suggest}}},
  booktitle = {Proceedings of the 2020 {{ACM SIGMOD International Conference}} on {{Management}} of {{Data}}},
  author = {Yan, Cong and He, Yeye},
  year = {2020},
  month = jun,
  pages = {1539--1554},
  publisher = {ACM},
  address = {Portland, OR, USA},
  doi = {10.1145/3318464.3389738},
  url = {https://dl.acm.org/doi/10.1145/3318464.3389738},
  eventtitle = {{{SIGMOD}}/{{PODS}} '20: {{International Conference}} on {{Management}} of {{Data}}},
  isbn = {978-1-4503-6735-6}
}

@inproceedings{lai2023DS1000,
  title = {{{DS-1000}}: {{A}} Natural and Reliable Benchmark for Data Science Code Generation},
  booktitle = {Proceedings of the 40th International Conference on Machine Learning},
  author = {Lai, Yuhang and Li, Chengxi and Wang, Yiming and Zhang, Tianyi and Zhong, Ruiqi and Zettlemoyer, Luke and Yih, Wen-Tau and Fried, Daniel and Wang, Sida and Yu, Tao},
  year = {2023},
  date = {2023-07-23/2023-07-29},
  series = {Proceedings of Machine Learning Research},
  volume = {202},
  pages = {18319--18345},
  publisher = {PMLR},
  url = {https://proceedings.mlr.press/v202/lai23b.html}
}

@article{baziotis2024Dias,
  title = {Dias: Dynamic Rewriting of Pandas Code},
  author = {Baziotis, Stefanos and Kang, Daniel and Mendis, Charith},
  year = {2024},
  month = mar,
  journal = {Proceedings of the ACM on Management of Data},
  volume = {2},
  number = {1},
  articleno = {58},
  numpages = {27},
  pages = {1--27},
  publisher = {Association for Computing Machinery},
  address = {New York, NY, USA},
  issn = {2836-6573},
  doi = {10.1145/3639313},
  url = {https://dl.acm.org/doi/10.1145/3639313}
}

@inproceedings{lu2024Xorbits,
  title = {Xorbits: {{Automating Operator Tiling}} for {{Distributed Data Science}}},
  shorttitle = {Xorbits},
  booktitle = {2024 {{IEEE}} 40th {{International Conference}} on {{Data Engineering}} ({{ICDE}})},
  author = {Lu, Weizheng and He, Kaisheng and Qin, Xuye and Li, Chengjie and Wang, Zhong and Yuan, Tao and Liao, Xia and Zhang, Feng and Chen, Yueguo and Du, Xiaoyong},
  year = {2024},
  date = {2024-05},
  pages = {5211--5223},
  issn = {2375-026X},
  doi = {10.1109/ICDE60146.2024.00392},
  url = {https://ieeexplore.ieee.org/document/10597861/?arnumber=10597861},
  urldate = {2024-07-25},
  eventtitle = {2024 {{IEEE}} 40th {{International Conference}} on {{Data Engineering}} ({{ICDE}})}
}

@article{petersohn2021Flexible,
  title = {Flexible Rule-Based Decomposition and Metadata Independence in Modin: A Parallel Dataframe System},
  shorttitle = {Flexible Rule-Based Decomposition and Metadata Independence in Modin},
  author = {Petersohn, Devin and Tang, Dixin and Durrani, Rehan and Melik-Adamyan, Areg and Gonzalez, Joseph E. and Joseph, Anthony D. and Parameswaran, Aditya G.},
  year = {2021},
  date = {2021-11},
  journal = {Proceedings of the VLDB Endowment},
  shortjournal = {Proc. VLDB Endow.},
  volume = {15},
  number = {3},
  pages = {739--751},
  issn = {2150-8097},
  doi = {10.14778/3494124.3494152},
  url = {https://dl.acm.org/doi/10.14778/3494124.3494152},
  urldate = {2023-03-23},
  langid = {english}
}

@misc{polarsDocs,
  author = {{Polars Project}},
  title = {Blazingly Fast DataFrame Library},
  howpublished = {\url{https://docs.pola.rs/}},
  note = {Official documentation. Accessed: 2026-04-18},
  year = {2026}
}

@misc{sparkSqlGuide,
  author = {{Apache Spark}},
  title = {Spark SQL, DataFrames and Datasets Guide},
  howpublished = {\url{https://spark.apache.org/docs/latest/sql-programming-guide.html}},
  note = {Official documentation. Accessed: 2026-04-18},
  year = {2026}
}

@inproceedings{armbrust2015Spark,
  title = {Spark {{SQL}}: {{Relational}} Data Processing in Spark},
  booktitle = {Proceedings of the 2015 {{ACM SIGMOD}} International Conference on Management of Data},
  author = {Armbrust, Michael and Xin, Reynold S. and Lian, Cheng and Huai, Yin and Liu, Davies and Bradley, Joseph K. and Meng, Xiangrui and Kaftan, Tomer and Franklin, Michael J. and Ghodsi, Ali and Zaharia, Matei},
  year = {2015},
  date = {2015},
  series = {SIGMOD '15},
  pages = {1383--1394},
  publisher = {Association for Computing Machinery},
  doi = {10.1145/2723372.2742797},
  url = {https://doi.org/10.1145/2723372.2742797},
  isbn = {978-1-4503-2758-9},
  pagetotal = {12}
}

@misc{ibisDocs,
  author = {{Ibis Project}},
  title = {Ibis: the portable Python dataframe library},
  howpublished = {\url{https://ibis-project.org/}},
  note = {Official project website and documentation. Accessed: 2026-04-18},
  year = {2026}
}

@misc{polarsPandasGuide,
  author = {{Polars Project}},
  title = {Coming from Pandas},
  year = {2026},
  url = {https://docs.pola.rs/user-guide/migration/pandas/},
  note = {Polars User Guide. Accessed: 2026-04-19}
}

@article{li2024CodeS,
  title = {{{CodeS}}: {{Towards}} Building Open-Source Language Models for Text-to-{{SQL}}},
  author = {Li, Haoyang and Zhang, Jing and Liu, Hanbing and Fan, Ju and Zhang, Xiaokang and Zhu, Jun and Wei, Renjie and Pan, Hongyan and Li, Cuiping and Chen, Hong},
  year = {2024},
  date = {2024-05},
  journal = {Proceedings of the ACM on Management of Data},
  volume = {2},
  number = {3},
  doi = {10.1145/3654930},
  url = {https://doi.org/10.1145/3654930}
}

@inproceedings{jimenez2024swebench,
  title={{SWE}-bench: Can Language Models Resolve Real-world Github Issues?},
  author={Carlos E Jimenez and John Yang and Alexander Wettig and Shunyu Yao and Kexin Pei and Ofir Press and Karthik R Narasimhan},
  booktitle={The Twelfth International Conference on Learning Representations},
  year={2024},
  url={https://openreview.net/forum?id=VTF8yNQM66}
}

@inproceedings{lei2025Spider,
  title = {Spider 2.0: {{Evaluating}} Language Models on Real-World Enterprise Text-to-{{SQL}} Workflows},
  booktitle = {International Conference on Learning Representations},
  author = {Lei, Fangyu and Chen, Jixuan and Ye, Yuxiao and Cao, Ruisheng and Shin, Dongchan and SU, Hongjin and Suo, Zhaoqing and Gao, Hongcheng and Hu, Wenjing and Yin, Pengcheng and Zhong, Victor and Xiong, Caiming and Sun, Ruoxi and Liu, Qian and Wang, Sida and Yu, Tao},
  year = {2025},
  date = {2025},
  volume = {2025},
  pages = {28691--28735},
  url = {https://proceedings.iclr.cc/paper_files/paper/2025/file/46c10f6c8ea5aa6f267bcdabcb123f97-Paper-Conference.pdf}
}

@inproceedings{li2023Can,
  title = {Can {{LLM}} Already Serve as {{A}} Database Interface? {{A}} Big Bench for Large-Scale Database Grounded Text-to-Sqls},
  booktitle = {Advances in Neural Information Processing Systems 36: {{Annual}} Conference on Neural Information Processing Systems 2023, {{NeurIPS}} 2023, New Orleans, {{LA}}, {{USA}}, December 10 - 16, 2023},
  author = {Li, Jinyang and Hui, Binyuan and Qu, Ge and Yang, Jiaxi and Li, Binhua and Li, Bowen and Wang, Bailin and Qin, Bowen and Geng, Ruiying and Huo, Nan and Zhou, Xuanhe and Ma, Chenhao and Li, Guoliang and Chang, Kevin Chen-Chuan and Huang, Fei and Cheng, Reynold and Li, Yongbin},
  year = {2023},
  date = {2023},
  url = {http://papers.nips.cc/paper_files/paper/2023/hash/83fc8fab1710363050bbd1d4b8cc0021-Abstract-Datasets_and_Benchmarks.html}
}

@inproceedings{chan2025mlebench,
  title={{MLE}-bench: Evaluating Machine Learning Agents on Machine Learning Engineering},
  author={Jun Shern Chan and Neil Chowdhury and Oliver Jaffe and James Aung and Dane Sherburn and Evan Mays and Giulio Starace and Kevin Liu and Leon Maksin and Tejal Patwardhan and Aleksander Madry and Lilian Weng},
  booktitle={The Thirteenth International Conference on Learning Representations},
  year={2025},
  url={https://openreview.net/forum?id=6s5uXNWGIh}
}

@misc{claudeCode2026,
  author = {{Anthropic}},
  title = {Claude Code},
  year = {2026},
  url = {https://www.anthropic.com/product/claude-code},
  note = {Product page. Accessed: 2026-04-19}
}

@misc{codexApp2026,
  author = {{OpenAI}},
  title = {Introducing the Codex app},
  year = {2026},
  url = {https://openai.com/index/introducing-the-codex-app/},
  note = {Published February 2, 2026. Accessed: 2026-04-19}
}

@article{abrahao2025Software,
  title = {Software Engineering by and for Humans in an {{AI}} Era},
  author = {Abrahão, Silvia and Grundy, John and Pezzè, Mauro and Storey, Margaret-Anne and Tamburri, Damian A.},
  year = {2025},
  date = {2025-05},
  journal = {ACM Trans. Softw. Eng. Methodol.},
  volume = {34},
  number = {5},
  publisher = {Association for Computing Machinery},
  location = {New York, NY, USA},
  issn = {1049-331X},
  doi = {10.1145/3715111},
  url = {https://doi.org/10.1145/3715111}
}

@misc{broihier2025PandasBench,
  author = {Broihier, Alex and Baziotis, Stefanos and Kang, Daniel and Mendis, Charith},
  title = {{{PandasBench}}: {{A Benchmark}} for the {{Pandas API}}},
  year = {2025},
  url = {http://arxiv.org/abs/2506.02345},
  doi = {10.48550/arXiv.2506.02345},

  note = {arXiv:2506.02345. Accessed: 2025-06-08},
}

@misc{yang2026ProgramBench,
  author = {Yang, John and Lieret, Kilian and Ma, Jeffrey and Thakkar, Parth and Pedchenko, Dmitrii and Sootla, Sten and McMilin, Emily and Yin, Pengcheng and Hou, Rui and Synnaeve, Gabriel and Yang, Diyi and Press, Ofir},
  title = {{{ProgramBench}}: Can Language Models Rebuild Programs From Scratch?},
  year = {2026},
  url = {https://arxiv.org/abs/2605.03546},
  doi = {10.48550/arXiv.2605.03546},

  note = {arXiv:2605.03546. Accessed: 2026-05-20},
}

@inproceedings{valenzuela2026Rust,
  title = {From {{C}} to Rust: {{Evaluating LLM}} Capabilities in Transpilation through Compilation Errors},
  booktitle = {High Performance Computing},
  author = {Valenzuela, Andrea and Gonzalez-Mallo, Marta and Gutierrez, Cristian and Garcia-Gasulla, Dario and Kestor, Gokcen and Royuela, Sara},
  year = {2026},
  date = {2026},
  pages = {311--324},
  publisher = {Springer Nature Switzerland},
  location = {Cham},
  isbn = {978-3-032-07612-0}
}

@misc{farrukh2026SafeTrans,
  title = {{{SafeTrans}}: {{LLM-assisted Transpilation}} from {{C}} to {{Rust}}},
  shorttitle = {{{SafeTrans}}},
  author = {Farrukh, Muhammad and Coskun, Baris and Palit, Tapti and Polychronakis, Michalis},
  year = {2026},
  date = {2026-04-22},
  eprint = {2505.10708},
  eprinttype = {arXiv},
  eprintclass = {cs.CR},
  doi = {10.48550/arXiv.2505.10708},
  url = {http://arxiv.org/abs/2505.10708},
  urldate = {2026-05-22},
  pubstate = {prepublished},
  note = {arXiv:2505.10708. Accessed: 2026-05-22}
}

@inproceedings{rocklin2015Dask,
  title = {Dask: Parallel Computation with Blocked Algorithms and Task Scheduling},
  author = {Rocklin, Matthew},
  year = {2015},
  booktitle = {Proceedings of the 14th Python in Science Conference},
  publisher = {SciPy},
  address = {Austin, Texas},
  pages = {126--132},
  doi = {10.25080/Majora-7b98e3ed-013},
  url = {https://conference.scipy.org/proceedings/scipy2015/matthew_rocklin.html}
}

@misc{pandasGitHub,
  author = {{The Pandas Development Team}},
  title = {pandas: A Powerful Python Data Analysis Toolkit},
  howpublished = {GitHub repository},
  note = {Accessed: 2026-11-02},
  url = {https://github.com/pandas-dev/pandas}
}

@article{kandel2012Enterprise,
  title = {Enterprise Data Analysis and Visualization: An Interview Study},
  author = {Kandel, Sean and Paepcke, Andreas and Hellerstein, Joseph M. and Heer, Jeffrey},
  year = {2012},
  month = dec,
  journal = {IEEE Transactions on Visualization and Computer Graphics},
  volume = {18},
  number = {12},
  pages = {2917--2926},
  issn = {1941-0506},
  doi = {10.1109/TVCG.2012.219},
  urldate = {2026-11-02}
}

@inproceedings{mozzillo2025Evaluation,
  title = {Evaluation of Dataframe Libraries for Data Preparation on a Single Machine},
  booktitle = {Proceedings 28th International Conference on Extending Database Technology, {{EDBT}} 2025, Barcelona, Spain, March 25-28, 2025},
  author = {Mozzillo, Angelo and Zecchini, Luca and Gagliardelli, Luca and Aslam, Adeel and Bergamaschi, Sonia and Simonini, Giovanni},
  editor = {Simitsis, Alkis and Kemme, Bettina and Queralt, Anna and Romero, Oscar and Jovanovic, Petar},
  year = {2025},
  pages = {337--349},
  publisher = {OpenProceedings.org},
  doi = {10.48786/EDBT.2025.27},
  url = {https://doi.org/10.48786/edbt.2025.27}
}

@article{kim2018Data,
  title = {Data Scientists in Software Teams: State of the Art and Challenges},
  author = {Kim, Miryung and Zimmermann, Thomas and DeLine, Robert and Begel, Andrew},
  year = {2018},
  month = nov,
  journal = {IEEE Transactions on Software Engineering},
  volume = {44},
  number = {11},
  pages = {1024--1038},
  issn = {1939-3520},
  doi = {10.1109/TSE.2017.2754374},
  urldate = {2026-11-02}
}

@misc{abdikhan2026PandasCorpus,
  author = {Abdikhan, Syrym and Hameed, Mazhar},
  title = {{PandasCorpus}: A Resource of Real-World {Pandas} Workflows and Usage Patterns},
  year = {2026},
  note = {arXiv:2608.14742},
  url = {https://arxiv.org/abs/2608.14742}
}

@misc{ma2026DataAgentBench,
  title = {Can {AI} Agents Answer Your Data Questions? A Benchmark for Data Agents},
  author = {Ma, Ruiying and Shankar, Shreya and Chen, Ruiqi and Chintamaneni, Adit and Lin, Yiming and Zeighami, Sepanta and Ghosh, Rajoshi and Gupta, Abhinav and Gupta, Anushrut and Gopal, Tanmai and Parameswaran, Aditya G.},
  year = {2026},
  note = {arXiv:2603.20576},
  url = {https://arxiv.org/abs/2603.20576}
}

@article{xu2026PrepBench,
  title = {{PrepBench}: How Far Are We from Natural-Language-Driven Data Preparation?},
  author = {Xu, Jingzhe and Wang, Rui and Wang, Jiannan and Li, Guoliang},
  journal = {Proceedings of the VLDB Endowment},
  year = {2026},
  volume = {19},
  number = {10},
  pages = {2866--2879},
  doi = {10.14778/3828612.3828638}
}

@misc{opencodeGitHub,
  author = {{OpenCode Contributors}},
  title = {{OpenCode}: The Open Source Coding Agent},
  howpublished = {GitHub repository},
  note = {Accessed: 2026-11-08},
  url = {https://github.com/anomalyco/opencode}
}

@inproceedings{yao2023ReAct,
  title = {{ReAct}: Synergizing Reasoning and Acting in Language Models},
  booktitle = {The Eleventh International Conference on Learning Representations (ICLR)},
  author = {Yao, Shunyu and Zhao, Jeffrey and Yu, Dian and Du, Nan and Shafran, Izhak and Narasimhan, Karthik R. and Cao, Yuan},
  year = {2023},
  publisher = {OpenReview.net},
  url = {https://openreview.net/pdf?id=WE_vluYUL-X}
}

@article{jin2025ELTBench,
  title = {{ELT-Bench}: An End-to-End Benchmark for Evaluating {AI} Agents on {ELT} Pipelines},
  author = {Jin, Tengjun and Zhu, Yuxuan and Kang, Daniel},
  year = {2025},
  month = oct,
  journal = {Proceedings of the VLDB Endowment},
  volume = {19},
  number = {2},
  pages = {84--98},
  doi = {10.14778/3773749.3773750},
  url = {https://dl.acm.org/doi/10.14778/3773749.3773750}
}

@article{zhang2024ReAcTable,
  title = {{ReAcTable}: Enhancing {ReAct} for Table Question Answering},
  author = {Zhang, Yunjia and Henkel, Jordan and Floratou, Avrilia and Cahoon, Joyce and Deep, Shaleen and Patel, Jignesh M.},
  year = {2024},
  month = apr,
  journal = {Proceedings of the VLDB Endowment},
  volume = {17},
  number = {8},
  pages = {1981--1994},
  doi = {10.14778/3659437.3659452},
  url = {https://dl.acm.org/doi/10.14778/3659437.3659452}
}

\onecolumn
\begingroup
\raggedbottom

\makeatletter
\define@key{dfArenaAppCaption}{type}{\def\@captype{#1}}
\define@key{dfArenaAppCaption}{font}{}
\def\captionsetup#1{\setkeys{dfArenaAppCaption}{#1}}
\def\captionof#1{\def\@captype{#1}\caption}
\makeatother

\let\balance\relax
\let\nobalance\relax

\definecolor{muted}{HTML}{657385}
\definecolor{linegray}{HTML}{CFD5DC}
\definecolor{gap}{HTML}{923F36}
\newtcolorbox{gapbox}[1]{enhanced,breakable,colback=red!3,colframe=gap,
  boxrule=0pt,leftrule=1.5pt,arc=0pt,left=5pt,right=5pt,top=4pt,bottom=4pt,
  before skip=7pt,after skip=7pt,fontupper=\small,title={#1},fonttitle=\small\bfseries,
  coltitle=gap,colbacktitle=red!5}
\lstset{language={},basicstyle=\ttfamily\footnotesize,numbers=left,
  numberstyle=\tiny\color{muted},numbersep=5pt,frame=l,
  rulecolor=\color{linegray},framerule=.6pt,xleftmargin=9pt,xrightmargin=0pt,
  framesep=4pt,breaklines=true,breakatwhitespace=false,columns=fullflexible,
  keepspaces=true,showstringspaces=false,aboveskip=5pt,belowskip=6pt}

\newtcolorbox{appmaterialbox}[2][]{enhanced,breakable,
  title={#2},title after break={#2 (continued)},
  colback=black!2,colframe=black!35,colbacktitle=black!55,coltitle=white,
  boxrule=.4pt,arc=2.5pt,left=7pt,right=7pt,top=5pt,bottom=5pt,
  toptitle=3pt,bottomtitle=3pt,fonttitle=\small\bfseries,fontupper=\small,
  before skip=7pt,after skip=7pt,pad at break*=2mm,#1}
\lstdefinestyle{appcode}{language={},basicstyle=\ttfamily\footnotesize,
  numbers=none,frame=single,backgroundcolor=\color{black!2},
  rulecolor=\color{linegray},framerule=.4pt,xleftmargin=0pt,xrightmargin=0pt,
  framesep=5pt,breaklines=true,breakatwhitespace=false,columns=fullflexible,
  keepspaces=true,showstringspaces=false,aboveskip=5pt,belowskip=7pt}

\appendices
\setcounter{table}{0}
\setcounter{figure}{0}
\counterwithin*{table}{section}
\counterwithin*{figure}{section}
\renewcommand{\thetable}{\Alph{section}\arabic{table}}
\renewcommand{\thefigure}{\Alph{section}\arabic{figure}}
\renewcommand{\theHtable}{dfarena.appendix.\Alph{section}.\arabic{table}}
\renewcommand{\theHfigure}{dfarena.appendix.\Alph{section}.\arabic{figure}}
\renewcommand{\theHsection}{dfarena.appendix.\Alph{section}}
\renewcommand{\theHsubsection}{\theHsection.\arabic{subsection}}

\section{Evaluation Framework}
\label{sec:appendix-framework}
\suppressfloats[t] 
\subsection{Workload Adaptation and Verification}
\label{sec:workload-review}
DataAgentBench provides enterprise-inspired analytical tasks together with dataset descriptions and hints containing domain knowledge and processing guidance~\cite{ma2026DataAgentBench}. PrepBench derives data-preparation tasks from the Preppin' Data challenges and provides complete requirements, a clarification knowledge base, and reference solutions~\cite{xu2026PrepBench}.
During experiment preparation, we identified inconsistencies among some task descriptions, reference implementations, ground-truth outputs, and validators. We therefore reviewed and curated the task assets before running the experiments.

We checked the task requirements against the input data, including column definitions, value meanings, join relationships, and calculation rules. We reviewed whether reference implementations performed the required filtering, joins, and aggregations, and executed them to check consistency among their outputs, ground-truth answers, and validators. For each inconsistency, we distinguished verifiable asset errors from business rules requiring clarification and documented the basis for the revision. 
We kept clarification-only rules separate from the initial requests to preserve the intended ambiguity of the Interactive mode tasks.

Table~\ref{tab:curation_examples} summarizes six representative examples of asset corrections and requirement clarification.
Table~\ref{tab:clarification_boundaries} illustrates initial queries we left unchanged. The relevant details could be clarified, inferred from context, or did not affect results on the supplied inputs.

\begin{table}[!htbp]
\centering
\caption{Representative issues identified during workload curation and the corresponding revisions. KB denotes the clarification knowledge base; GT denotes ground truth.}
\label{tab:curation_examples}
\footnotesize
\setlength{\tabcolsep}{5pt}
\renewcommand{\arraystretch}{1.16}
\begin{tabularx}{\textwidth}{@{}>{\raggedright\arraybackslash}p{.13\textwidth}>{\raggedright\arraybackslash}X>{\raggedright\arraybackslash}X>{\raggedright\arraybackslash}X@{}}
\toprule
\textbf{Task} & \textbf{Issue} & \textbf{Evidence} & \textbf{Revision}\\
\midrule
DAB\newline GitHub task 1 & The validator misinterprets percentages and fractions. & For a reference proportion of $1/3$, it rejects \texttt{33.33\%} and \texttt{1/3}, but accepts the incorrect \texttt{0.33\%}. & Normalize percentages and fractions before applying the existing comparison criterion; keep the reference ratio.\\
\addlinespace
DAB\newline GoogleLocal task 3 & Equivalent weekday ranges receive different verdicts. & With identical businesses, hours, and ratings, \emph{Tue--Thu: Closed} passes, but \emph{Tuesday--Thursday: Closed} fails. & Normalize weekday names and abbreviations before expanding ranges; keep the reference business answers.\\
\addlinespace
DAB\newline BookReview task 1 & The query and hints omit rating weights and edition selection. & Averaging individual ratings and book-level means gives different weights; edition dates can assign a book to different decades. & Specify equal weight per review and the supplied edition, choosing the earliest published edition when several are present. These are explicit conventions, not evidence of an incorrect reference value.\\
\midrule
PrepBench\newline Case 215 & A truncated calendar produces incorrect year-end GT rows. & Two rows assigned to December belong to January 2024 and must be excluded under the query's reporting rules; the output should have 501 rather than 503 rows. & Extend the calendar and use actual working-day boundaries; align the full requirements, KB, reference, and GT while preserving the query and inputs.\\
\addlinespace
PrepBench\newline Case 255 & The full requirements and KB omit a required classification map. & The reference merges labels such as \texttt{Moving Average} into \texttt{Moving Calculation}; a generic standardization instruction does not determine these mappings. & Add the existing mapping pairs and pass order to the full requirements and KB; preserve the reference classification and GT.\\
\addlinespace
PrepBench\newline Case 280 & Reference date parsing contradicts the declared formats. & A resolution date of \texttt{2023-09-12} is read as December 9. Correct parsing changes 25 inclusion decisions and retains 50 records rather than 53. & Follow the declared format priority, remove the swapped-date rule from the KB, and align the reference and GT; preserve the inputs.\\
\bottomrule
\end{tabularx}
\end{table}

\begin{table}[!htbp]
\centering
\caption{Examples of initial task requirements that may raise clarification questions for agents.}
\label{tab:clarification_boundaries}
\footnotesize
\setlength{\tabcolsep}{5pt}
\renewcommand{\arraystretch}{1.16}
\begin{tabularx}{\textwidth}{@{}>{\raggedright\arraybackslash}p{.13\textwidth}>{\raggedright\arraybackslash}X>{\raggedright\arraybackslash}X>{\raggedright\arraybackslash}X@{}}
\toprule
\textbf{Task} & \textbf{Initial requirement} & \textbf{Potential clarification question} & \textbf{Reason for retaining the query}\\
\midrule
PrepBench\newline Case 142 & Count new cases lodged ``after the beginning of the quarter,'' separately from opening cases. & Should cases lodged on the first day of the quarter be included? & The context supports inclusion. The complete requirements explicitly include the boundary date, which can be confirmed through clarification.\\
\addlinespace
PrepBench\newline Case 262 & Join couples to a gift lookup. The initial query does not specify how to handle unmatched couples. & If a couple has no matching gift, should it be kept with a blank gift or excluded? & All ten supplied couples match exactly one gift, so inner and left joins give the same result. The complete requirements specify keeping unmatched couples with a blank gift.\\
\addlinespace
PrepBench\newline Case 242 & Report wins and losses ``for each of our Players of Interest,'' with a \texttt{Player of Interest} output field. & If both players qualify, should the match contribute a separate record for each player? & The query and output field support the player perspective: a match contributes a win for one eligible player and a loss for the other.\\
\bottomrule
\end{tabularx}
\end{table}

\subsection{Coding Agent Execution}
\label{sec:appendix-agent-prompts}
Each task is executed in an isolated Docker container, where the agent can access only the materials authorized for that run. Task inputs are mounted read-only, and a writable workspace is provided for code and outputs. The runner enforces a time limit. During generation, the agent can inspect execution results and repair its program, but cannot access reference answers. After generation, a separate evaluation stage checks the generated solution's outputs against the task's reference answers and validation rules.

Within this environment, the coding agent receives instructions to read the task query, authorized context, and input data, then generate and execute a solution using the target DataFrame backend. The target backend is required for the main DataFrame computation; pandas cannot substitute for it in non-pandas runs.
Below are two example prompts given to the coding agent.

\begin{appmaterialbox}[breakable=false]{Coding Agent Prompt for DAB Direct mode}
Read only \path{/workspace/data}, \path{/workspace/context}, and \path{/workspace/query.md.} Resolve dataset-relative paths from \path{/workspace}. Put code and intermediate files under \path{/workspace/work.} Do not modify the input files. Do not read hidden answers, validators, reference solutions, or other runs. Use this backend: Use pandas as the main dataframe backend for loading, transformation, and computation. Generate \path{/workspace/work/solution.py}, execute it, repair failures, and write \path{/workspace/work/answer.json} with exactly \texttt{\{"answer": "<concise final answer>"\}}. Do not hard-code the answer.

Question: Which decade of publication (e.g., 1980s) has the highest average rating among decades with at least 10 distinct books that have been rated? Return the decade with the highest average rating.

\end{appmaterialbox}
\begin{appmaterialbox}[breakable=false]{Coding Agent Prompt for PrepBench Interactive mode}
Read \path{/workspace/query.md} and inspect the input files under \path{/workspace/inputs.}
Implement the requested data processing task using pandas as the main dataframe backend for loading, transformation, and computation.

This is an interactive requirement-clarification task. Inspect the input data yourself. When a business requirement is unclear, call the \texttt{clarification.ask} MCP tool. The tool call is blocking: wait for its complete answer before continuing, and do not repeat a question whose answer has arrived. Use the returned answers to guide implementation. You may send multiple questions in one call. Do not create new clarification sessions.
Use the clarification service during task solving only. 

Write and run \path{/workspace/work/solution.py}, and save the requested output under \path{/workspace/work/outputs/.}
Do not include clarification-service HTTP calls in \texttt{solution.py}.

\end{appmaterialbox}

In Interactive mode, we provide a simulated user implemented as an LLM-based service and exposed through an MCP tool named \texttt{clarification.ask}. When the coding agent encounters unclear or ambiguous requirements, it can ask the simulated user clarification questions. The simulated user answers these questions using the complete, clarified task context established during curation. The agent receives the answers and uses them to guide its solution.





\section{Failure Taxonomies and Representative Cases}
\label{sec:appendix-failure-cases}
\subsection{NLDG: Failure Taxonomy and Cases}
For each failed run in NL-driven DataFrame generation, we compare the requirements the agent received with its program and the recorded outcome. We use this evidence to assign one primary cause (Table~\ref{tab:failure-taxonomies}). Nine cases from DataAgentBench (DAB) and PrepBench illustrate agent-side failures (NA) and specification or clarification issues (NH).

\par\medskip
{\captionof{table}{Agent-side failures (NA). All six runs used pandas in Clarified mode.}
\label{tab:app-agent-failure-cases}
\small\setlength{\tabcolsep}{5pt}\renewcommand{\arraystretch}{1.12}
\noindent\begin{tabularx}{\linewidth}{@{}>{\raggedright\arraybackslash}p{.22\linewidth}>{\raggedright\arraybackslash}p{.30\linewidth}>{\raggedright\arraybackslash}X@{}}
\toprule
\textbf{Category and task} & \textbf{What the task required} & \textbf{What the agent did}\\
\midrule
\textbf{NA1}\enspace Task planning\newline DAB PATENTS 2 &
Report one year per patent technology group. Choose the year with the highest exponential moving average of filings within that group. &
GLM-5.3 compared the groups' peaks and reported only the two groups tied for first. It omitted 21 of the 23 required groups, including baking (A21), whose peak year was 2015.\\\addlinespace[4pt]
\textbf{NA2}\enspace Data interpretation\newline PrepBench 030 &
Keep tweets that report both water and air temperatures. &
One tweet reported water at $1.7\,^{\circ}\mathrm{C}$ and air at $-0.6\,^{\circ}\mathrm{C}$. GLM-5.3's code could not read the minus sign and dropped the entire tweet.\\\addlinespace[4pt]
\textbf{NA3}\enspace Operation errors\newline PrepBench 124 &
Exclude the entire evolution group if a member has a special form. Beedrill has one, so the rule also excludes Weedle, a member of its group. &
Kimi K3 filtered by the names on the list. It removed Beedrill but kept Weedle. Its output had 12 rows. The reference had 10.\\\addlinespace[4pt]
\textbf{NA4}\enspace Workflow errors\newline PrepBench 173 &
Use the full episode to time each Gameplay segment. One started at 4:02:29 and gave way to a non-Gameplay segment at 4:02:41, just 12 seconds later. &
GLM-5.3 removed the non-Gameplay records first. It missed the change at 4:02:41 and counted until the episode ended, reporting 41 minutes and 51 seconds.\\\addlinespace[4pt]
\textbf{NA5}\enspace Output delivery\newline DAB StockMarket 1 &
Report the highest adjusted closing price as a JSON string. &
GLM-5.3 got the price right. It wrote \texttt{18.44} where the file required \texttt{"18.44"}. The runner rejected the file before scoring.\\\addlinespace[4pt]
\textbf{NA6}\enspace Incomplete solution\newline DAB CVE 1 &
Count vulnerabilities published in 2023 that appear in the Known Exploited Vulnerabilities catalog and affect an Apache product. &
GLM-5.3 reached the time limit without submitting a count. The runner had no answer to score.\\
\bottomrule
\end{tabularx}\par}

\par\medskip
{\captionof{table}{Human-side Specification and clarification issues (NH).}
\label{tab:app-clarification-failure-cases}
\small\setlength{\tabcolsep}{5pt}\renewcommand{\arraystretch}{1.12}
\noindent\begin{tabularx}{\linewidth}{@{}>{\raggedright\arraybackslash}p{.22\linewidth}>{\raggedright\arraybackslash}p{.30\linewidth}>{\raggedright\arraybackslash}X@{}}
\toprule
\textbf{Category and task} & \textbf{What the agent was told} & \textbf{How this affected the answer}\\
\midrule
\textbf{NH1}\enspace Unclear task rules\newline PrepBench 005\newline \emph{Direct, pandas} &
Convert weekday names to calendar dates. The task did not say which week to start from. &
GPT-6 Astra chose 1900-01-01 for the first Monday. The reference used 2019-06-17. Both are Mondays, and the input does not distinguish them.\\\addlinespace[4pt]
\textbf{NH2}\enspace Unclear output rules\newline PrepBench 151\newline \emph{Clarified, pandas} &
Use lowercase when matching complaint keywords. The task did not specify how to capitalize the keywords in the output. &
GLM-5.3 matched in lowercase, then copied \texttt{Price} from the keyword list. The reference contained \texttt{price}, so the evaluator flagged a mismatch.\\\addlinespace[4pt]
\textbf{NH3}\enspace Clarification issues\newline DAB IMDb 8\newline \emph{Interactive, PySpark} &
The question placed no restriction on the names of voice actresses. The simulated user brought up a shared hint about names containing \texttt{An}. &
GPT-6 Astra asked whether to keep only names containing \texttt{An}. The simulated user said yes. Applying this filter excluded Aaron, Caroline, the actress in the reference answer (Appendix~\ref{sec:appendix-interaction-cases}).\\
\bottomrule
\end{tabularx}\par}

\par\medskip
\noindent\textbf{How we distinguish similar cases}

\noindent We distinguish NA1, NA3, and NA4 by asking what needs to change in the program. In \textbf{NA1}, the agent pursues the wrong objective. The patent task asks for the year with the highest exponential moving average of filings in each technology group. The agent compared peaks across groups and reported only the two tied for first. In \textbf{NA3}, the agent understands the objective but carries out a step incorrectly. Beedrill's special form disqualifies its entire evolution group. Filtering individual Pok\'emon removed Beedrill but kept Weedle from the same group. In \textbf{NA4}, the agent performs the required operations in the wrong order. Filtering for gameplay before timing the segments removed the record that marked a segment's end.

\par\smallskip
\noindent For NA5 and NH2, we check whether the task stated the evaluator's output rule. In \textbf{NA5}, the agent violates an explicit rule. StockMarket required the price as a JSON string. The agent computed the correct price but submitted the number \texttt{18.44} instead of the string \texttt{"18.44"}. In \textbf{NH2}, the task omits the rule. PrepBench~151 required lowercase for matching keywords but left output capitalization unspecified. The evaluator rejected the agent's \texttt{Price} because it expected \texttt{price}.

\par
\begingroup
\subsection{PWM: Failure Taxonomy and Cases}
\small
\newcommand{\pwmcode}[1]{\par\smallskip{\ttfamily\footnotesize\raggedright #1\par}}
For code transpilation, we compare the source pandas program with the translated program and its recorded results. The source program, executed with pandas 2.3.3, defines the behavior to preserve. For semantic regeneration, we also inspect the recovered specification given to the agent. The seven cases below illustrate P1--P7 in Table~\ref{tab:rq1p_taxonomy}. Each run receives one primary category; a case may have additional defects. Code excerpts below are shortened, with local variable names simplified.

\par\medskip
{\small\setlength{\tabcolsep}{5pt}\renewcommand{\arraystretch}{1.05}
\begin{longtable}{@{}>{\raggedright\arraybackslash}p{.21\linewidth}>{\raggedright\arraybackslash}p{.34\linewidth}>{\raggedright\arraybackslash}p{\dimexpr.45\linewidth-20pt\relax}@{}}
\caption{Representative PWM failures.}
\label{tab:app-pwm-code-failure-cases}\\
\toprule
\textbf{Category and task} & \textbf{Reference behavior or requirement} & \textbf{Observed deviation}\\
\midrule\endfirsthead
\multicolumn{3}{l}{\tablename~\thetable{} (continued)}\\
\toprule
\textbf{Category and task} & \textbf{Reference behavior or requirement} & \textbf{Observed deviation}\\
\midrule\endhead
\bottomrule\endfoot
\textbf{P1}\enspace Implicit pandas\newline koko1998 / Summer products\newline \emph{Polars} &
Select duplicate product records using pandas \texttt{duplicated()}. Its default excludes the first occurrence of each repeated row, returning 34 records.\pwmcode{\detokenize{df[df.duplicated()]}} &
Kimi K3 used Polars \texttt{is\_duplicated()}, which marks every occurrence of a repeated row. The translated filter returned 68 records.\pwmcode{\detokenize{df.filter(df.is_duplicated())}}\\\addlinespace[4pt]
\textbf{P2}\enspace Data interpretation\newline dbatao / Housing data\newline \emph{Ibis} &
Read the housing CSV and count missing masonry-veneer types. Pandas treats both the literal tokens \texttt{None} and \texttt{NA} as missing. After filtering, the count is 1,764.\pwmcode{\detokenize{pd.read_csv(path)}} &
GPT-6.1 Sol configured the reader to recognize empty strings and \texttt{NA}, but not \texttt{None}. It counted only 24 missing values, retaining 1,740 \texttt{None} tokens as text.\pwmcode{\detokenize{con.read_csv(path, nullstr=["", "NA"])}}\\\addlinespace[4pt]
\textbf{P3}\enspace Operation errors\newline ersinsen / Fraud EDA\newline \emph{Ibis} &
Compute a correlation matrix and retain only entries with $0.5 < |r| < 1$. The diagonal entries are exactly 1 in the reference and are therefore excluded.\pwmcode{\detokenize{r = df.corr(numeric_only=True).abs()}\\\detokenize{r[(r > 0.5) & (r < 1)]}} &
GPT-6.1 Sol applied the same mask to Ibis correlations. Some diagonal entries evaluated to \texttt{0.9999999999999999} and passed the strict upper bound. The candidate kept these diagonal entries instead of masking them out as the reference did.\pwmcode{\detokenize{v = ibis_correlation_value}\\\detokenize{abs(v) if v is not None}\\\detokenize{  and .5 < abs(v) < 1 else None}}\\\addlinespace[4pt]
\textbf{P4}\enspace Workflow errors\newline artgor / EDA and models\newline \emph{Ibis} &
Compute category proportions over all records, including missing values, then display the five most frequent categories.
\pwmcode{\detokenize{train["id_11"].value_counts(}\\\detokenize{  dropna=False,}\\\detokenize{  normalize=True).head()}} &
GLM-5.3 selected five categories before computing proportions. The smaller denominator inflated the missing-value category's share from 76.13\% to 76.83\%.
\pwmcode{\detokenize{counts = counts.order_by(}\\\detokenize{  ibis.desc("count")).limit(5)}\\\detokenize{counts.mutate(proportion=}\\\detokenize{  counts["count"] /}\\\detokenize{  counts["count"].sum())}}\\\addlinespace[4pt]
\textbf{P5}\enspace Incomplete solution\newline jafethsm / Movie ratings\newline \emph{Polars} &
Translate the supplied pandas notebook and deliver the completed candidate notebook.\pwmcode{\detokenize{Required artifact: solution.ipynb}} &
The agent did not deliver \texttt{solution.ipynb}.\\\addlinespace[4pt]
\textbf{P6}\enspace Materialization errors\newline penny8 / my-sub1\newline \emph{PySpark} &
Display counts by month, day, and weekday: six, 31, and seven category counts, respectively.\pwmcode{\detokenize{test["month"].value_counts()}\\\detokenize{  .sort_index()}} &
GLM-5.3 left Spark DataFrames as notebook results. The recorded outputs contained schemas rather than the computed counts. The required values were not delivered.\pwmcode{\detokenize{counts = test.groupBy("month")}\\\detokenize{  .count().orderBy("month")}\\\detokenize{display(counts)}\\\detokenize{# Output: DataFrame[month: int, count: bigint]}}\\
\addlinespace[4pt]
\textbf{P7}\enspace Unclear task rules\newline koko1998 / Summer products\newline \emph{Polars; semantic} &
Merge color and size labels using the explicit mapping dictionaries in the source program.\pwmcode{\detokenize{colors.replace(}\\\detokenize{  {"lightblue": "blue",}\\\detokenize{   "navyblue": "blue", ...},}\\\detokenize{  inplace=True)}} &
The recovered specification instead told GPT-6 Astra to preserve normalized labels without merging synonyms. These instructions conflict with the reference transformations, so the resulting mismatch cannot be attributed solely to the agent's implementation.\pwmcode{\textrm{Recovered specification (paraphrase):}\\\textrm{Preserve labels; do not merge synonyms.}}\\
\bottomrule
\end{longtable}}

\par\medskip
\noindent\textbf{How we distinguish similar cases}

\noindent In \textbf{P1}, a corresponding backend operation does not preserve an implicit pandas convention. Examples include excluding the first occurrence when identifying duplicates (\texttt{duplicated(keep='first')}), excluding missing keys or values from grouping and counting (\texttt{groupby(dropna=True)} and \texttt{value\_counts(dropna=True)}), and using linear interpolation for quantiles (\texttt{quantile(interpolation='linear')}). Here, \texttt{keep='first'}, \texttt{dropna=True}, and \texttt{interpolation='linear'} are pandas defaults that affect results even when omitted from the source code.

\par\smallskip
\noindent In \textbf{P2}, the program misinterprets input values or fields. For example, in the housing-data task, the candidate CSV reader treats the token \texttt{None} as ordinary text, whereas the source pandas reader recognizes it as a missing value. We classify loading and parsing defects under P2 even when pandas defaults explain the reference behavior.

\par\smallskip
\noindent In \textbf{P3}, a translated operation fails to preserve the required computation. For example, in the correlation calculation, numerical roundoff changes which entries pass the mask. This changes the selected results, rather than merely their displayed precision.

\par\smallskip
\noindent In \textbf{P4}, the error lies in the order or dependencies between processing steps. For example, in the category-proportion calculation, the candidate selects the five most frequent categories before normalization. This changes the denominator from the count of all records to the count within those five categories, inflating their proportions.

\par\smallskip
\noindent \textbf{P5} means the agent did not deliver a completed solution. For example, it produced no \texttt{solution.ipynb}. A submitted notebook that fails because of an incorrect API call is classified as P3, rather than P5.

\par\smallskip
\noindent In \textbf{P6}, a program is present, but a required result remains a lazy expression or schema instead of computed values. For example, the ride-count notebook displays Spark DataFrame schemas instead of the month, day, and weekday counts. P6 does not include display truncation. If the computed results are correct and only their display is truncated, we judge the result as correct.

\par\smallskip
\noindent Recovering a natural-language specification from code is not always straightforward: the specification may omit or distort rules encoded in the source program. \textbf{P7} captures these specification errors. For example, the source program merges color labels using a mapping dictionary, but the recovered specification instructs the agent to preserve those labels without merging synonyms. 


\endgroup\par

\FloatBarrier
\section{Clarification Guidance Skill}
\label{sec:appendix-clarification-guidance}

\subsection{Clarification Guidance}
In our interactive runs, we saw agents choose one of several plausible interpretations of a business rule without asking the simulated user which one to use. In other runs, the agent asked about a rule but did not apply the user's reply correctly in its program. We designed a reusable clarification skill to help agents decide when to ask, what to clarify, and how to use the reply.

The first three panels summarize the instructions we gave the agent. The fourth gives the tool protocol shared by all conditions that allowed questions.

\begin{appmaterialbox}{When to ask}
Check the request, instructions, earlier replies, and relevant data. Follow explicit rules and use any choice the user has allowed. If two interpretations remain plausible and the choice could change what you compute or deliver, ask before implementing the affected step. This also applies to choices that arise during a calculation. You need not compute both answers first. Ask one neutral question per unresolved decision. A common convention or library default does not settle a business rule the user left open.
\end{appmaterialbox}

\begin{appmaterialbox}{What to clarify}
Use these ten checks to identify decisions the available evidence leaves open.

\par\vspace{1pt}\noindent\textbf{1. Scope and eligibility.} Which entities, statuses, or roles qualify? After checking the join keys, ask whether to keep unmatched records if the inclusion rule is still unclear.

\par\vspace{1pt}\noindent\textbf{2. Metrics and baselines.} Check how the metric is calculated and which baseline it uses. A familiar metric name can have more than one definition.

\par\vspace{1pt}\noindent\textbf{3. Entities and aggregation.} Inspect identifiers and relationships first. What counts as one event? How should duplicates, conflicting records, or multiple memberships count? Check which denominator a ratio uses and how observations are weighted in an average.

\par\vspace{1pt}\noindent\textbf{4. Missing values, zeros, and gaps.} Distinguish an unknown value from an event that did not occur or a field that does not apply. Ask how to represent periods or categories with no records when the task leaves the choice open.

\par\vspace{1pt}\noindent\textbf{5. Dates and time windows.} Which event date determines inclusion? Check the window boundaries, how to measure duration, and the date at which a state should be recorded.

\par\vspace{1pt}\noindent\textbf{6. Order of operations and starting values.} Would changing the order of filtering, deduplication, or aggregation change the business result? Check the initial value for a running calculation. Implement any order or formula already specified.

\par\vspace{1pt}\noindent\textbf{7. Rankings, ties, and cutoffs.} Clarify how to rank or handle ties at a cutoff if the choice affects the result. Apply any tie rule or freedom of choice already given.

\par\vspace{1pt}\noindent\textbf{8. Output, units, and precision.} What does each output row represent? Check required fields, units, and when to round. Follow the requested format. Do not ask for grading tolerances or the final answer.

\par\vspace{1pt}\noindent\textbf{9. Anomalous values.} Check parsing, units, and arithmetic first. If the task leaves open how to treat the value and different choices could change the result, ask whether to keep, exclude, or adjust it.

\par\vspace{1pt}\noindent\textbf{10. Conflicting requirements.} Check which records and conditions each rule covers and whether an explicit priority resolves the conflict. If both still apply, identify the disagreement and ask which rule governs it.
\end{appmaterialbox}

\begin{appmaterialbox}{How to use the reply}
Check whether the reply answers your question and agrees with the explicit requirements. Apply the confirmed rule to the entities and conditions it covers, then verify that the code you ran and the final output follow it.

Within the remaining budget, follow up on incomplete or contradictory replies about points the user can address. If a point remains unresolved, proceed with independent work and report the limitation through an allowed channel. Keep the required output format and handle debugging yourself.
\end{appmaterialbox}

\begin{appmaterialbox}{Clarification tool protocol}
One call to \texttt{clarification.ask} can include several questions. Use at most 3 calls, with up to 10 question strings per call and 25 distinct semantic questions overall. Two independent questions in one string count as two. Wait for the full reply. The service supplies authorized rules. It cannot inspect data, compute answers, or write code. A reply giving no further rule leaves the issue open.
\end{appmaterialbox}

\subsection{Clarification Experiments}
An agent may ask the right question even without the skill. To find out what the guidance adds, we ran a controlled experiment. With the same rules withheld from the same tasks, we compared pass rates when agents worked without clarification, could ask the simulated user on their own, or could ask with the skill.

\subsubsection{Purpose and Design}
For each of 15 DataAgentBench tasks, we identified two business rules ($R_1$ and $R_2$) and varied which rules appeared in the request (Table~\ref{tab:appendix-clarification-design}). In StockMarket task~4, $R_1$ ranks stocks by the number of up days minus the number of down days. Rule $R_2$ compares each day's closing price with its opening price and excludes ties. Without $R_2$, an agent might compare the closing price with the previous day's close. A stock that closes above its opening price but below the previous close counts as up under the intended rule and down under the alternative.

{\centering\par\smallskip
\begin{minipage}{.82\linewidth}
\captionof{table}{Rules and access to clarification in the six conditions.}
\label{tab:appendix-clarification-design}
\centering\small\renewcommand{\arraystretch}{1.13}
\begin{tabular*}{\linewidth}{@{\extracolsep{\fill}}lccc@{}}
\toprule
\textbf{Rules given} & \textbf{No questions} & \textbf{Can ask} & \textbf{Can ask, with skill}\\
\midrule
Both $R_1$ and $R_2$ & F & A3 & --\\
Only $R_2$ & S & -- & --\\
Neither rule & M & A1 & A2\\
\bottomrule
\end{tabular*}
\end{minipage}\par\smallskip}

With both rules withheld, M, A1, and A2 correspond to the three settings above. A1 and A2 use the same simulated user. Only A2 includes the skill.

We ran GPT-6 Astra and Kimi K3 on four backends in all six conditions (720 runs). Each condition covered the same 60 task--backend configurations per model. We scored answers against both rules, so a reasonable interpretation could fail when we withheld a rule.

\subsubsection{Paired Comparisons and Findings}
Figure~\ref{fig:appendix-guidance-task-effects} shows the results by task. Each count below is out of 60.

\noindent\textbf{F, S, M. Omitting rules.}
Without access to clarification, GPT-6 Astra passed 59 configurations with both rules, 42 with only $R_2$, and 35 with neither. Kimi K3 passed 43, 24, and 22, respectively.

\smallskip\noindent\textbf{M versus A1. Asking for missing rules.}
When we withheld both rules, allowing questions raised GPT-6 Astra's count from 35 to 56 and Kimi K3's from 22 to 31. Relative to F, the shortfall fell from 24 passes to 3 for GPT-6 Astra and from 21 to 12 for Kimi K3.

\smallskip\noindent\textbf{A1 versus A2. Adding written guidance.}
Kimi K3 rose from 31 to 37 passes (51.7\% to 61.7\%). Nine configurations changed from fail to pass and three from pass to fail. Its mean agent cost per run rose from \$0.246 to \$0.322. GPT-6 Astra passed the same 56 configurations in both conditions.

\smallskip\noindent\textbf{F versus A3. Asking when both rules are given.}
GPT-6 Astra passed 59 configurations in each condition, with one gain and one loss. Kimi K3 went from 43 to 45, with five gains and three losses. For both models the net gain from allowing questions was larger when we withheld both rules.

\par\smallskip
{\centering
\includegraphics[width=.87\textwidth]{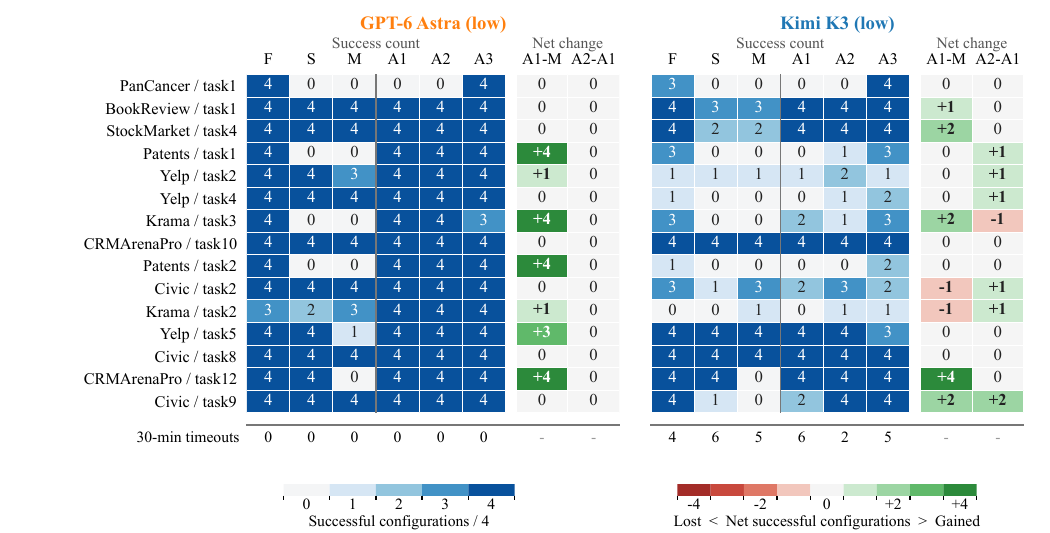}
\captionof{figure}{Passing backends per task and condition (0--4). A1$-$M and A2$-$A1 give the net changes from allowing questions and adding the skill, respectively. A gain on one backend can offset a loss on another. The bottom row counts timeouts.}
\label{fig:appendix-guidance-task-effects}
\par}

\FloatBarrier\section{Backend-Specific Agent Trajectories}
\label{sec:appendix-backend-trajectories}
\subsection{Filling the store manager column in PrepBench 078}
In RQ1, all four models averaged more tool calls on Ibis than on pandas for PrepBench tasks with clarified requirements (Table~\ref{tab:trajectory-three-settings}). We examine task~078, which all four solved on all four backends. We compare their final programs and trace what each model fixed on Ibis.

The user wants a manager and a sales target for each of nine stores. The CSV names a manager only at the start of each manager's block. St~Ives has Tom in row~4. Exeter, the next store, has a sales target of 7,500 and a blank manager. It keeps the 7,500 and inherits Tom. All six blanks must be filled in input order, although the completed rows can be returned in any order.

Table~\ref{tab:app-backend-expressions} compares GPT-6 Astra's four final programs. The pandas and Polars programs fill each blank using the order in which they read the CSV. An Ibis or PySpark table has no inherent row order, so the window needs an ordering key to determine which store precedes Exeter. GPT-6 Astra therefore records each store's position in the CSV and orders the window by that position. At Exeter, the window spans rows~1 through~5. Its last nonblank manager is Tom at St~Ives in row~4.

\par\medskip\noindent\begin{minipage}{\linewidth}
\captionsetup{type=table}\caption{How GPT-6 Astra fills blank manager names in its four final programs.}
\label{tab:app-backend-expressions}
{\small\setlength{\tabcolsep}{4pt}\renewcommand{\arraystretch}{1.16}
\begin{tabularx}{\linewidth}{@{}l>{\raggedright\arraybackslash}p{.375\linewidth}>{\raggedright\arraybackslash}X@{}}
\toprule
\textbf{Backend} & \textbf{Fill operation} & \textbf{Order used for the fill}\\
\midrule
pandas & \texttt{ffill()} & CSV input order\\
Polars & \texttt{forward\_fill()} & CSV input order\\
Ibis & SQL \texttt{LAST\_VALUE} with \texttt{IGNORE NULLS} & Position added before loading the table\\
PySpark & \texttt{last(...,} \texttt{ignorenulls=True)} & Source-line index assigned before creating the DataFrame\\
\bottomrule
\end{tabularx}}
\end{minipage}\par\medskip

Preserving row order solved only part of the problem on Ibis. GPT-6 Astra's first output contained only the three stores with a manager named in the CSV. When it inspected the generated SQL, it found that the window already ended at the correct row for Exeter. But \texttt{LAST\_VALUE} returned the blank on that row, and the script then dropped Exeter when it removed rows with missing managers. GPT-6 Astra added \texttt{IGNORE NULLS} to carry Tom forward from row~4. After fixing a table alias error, the script returned all nine stores.

\begin{lstlisting}[style=appcode]
LAST_VALUE("Store Manager" IGNORE NULLS) OVER (
    ORDER BY {quoted_order}
    ROWS BETWEEN UNBOUNDED PRECEDING AND CURRENT ROW
)
\end{lstlisting}

GPT-6.1 Sol's first output also contained only the three stores with named managers. It then started a new group at each nonblank manager name in CSV order. St~Ives started Tom's group. Exeter's blank kept it in that group, so the program filled in Tom and returned all nine stores.

\noindent\begin{minipage}{\linewidth}
Kimi K3 kept Exeter in its Ibis output but assigned it to Jenny. After its call to \texttt{fill\_forward()} failed on the Ibis string column, it used the CSV's \texttt{Row ID} to order the stores and tried to start a new group at each manager name. At Exeter, only Jenny and Tom had appeared, so Exeter belonged in group~2. When Kimi K3 printed the group numbers, every row showed~3. The window had counted all three names in the file for every store, putting them all in one group under Jenny. Kimi K3 ended the count at the current row. Exeter then fell in Tom's group.

\begin{lstlisting}[style=appcode]
w = ibis.window(
    order_by=ordered["_seq"], rows=(None, 0)
)
grp = mgr_col.notnull().cast("int64").sum().over(w)
\end{lstlisting}
\end{minipage}\par\smallskip

GLM-5.3 encountered two errors before its Ibis query returned any rows. The SQL parser rejected the placement of \texttt{IGNORE NULLS}, so GLM-5.3 moved it inside \texttt{LAST\_VALUE(...)}. The engine then could not find the input table. After registering the table under the name used in its query, GLM-5.3 recovered all nine stores with the correct managers on its third execution.

\subsection{Tool calls and token use}
For task~078, we counted one repair each time an agent changed its script after an error or incorrect output and ran it again. On pandas and Polars, each model ran its script just once. On Ibis, GPT-6 Astra and Kimi K3 each made five repairs, using 9 and 18 tool calls, respectively. Kimi K3's 18 calls included intermediate checks, such as printing the group number for each store. GPT-6.1 Sol made three repairs in eight tool calls on Ibis. GLM-5.3 made two repairs in 10 tool calls on Ibis. On PySpark, only GPT-6 Astra needed a repair. It changed how it passed the CSV schema.

Table~\ref{tab:app-backend-resources} reports completed tool calls by ID and sums token usage across model calls in each run. Each model used the most output tokens on Ibis in this case. Kimi K3 used 3,210 on Ibis and 504 on pandas.

\par\medskip
{\centering\begin{minipage}{.68\linewidth}
\captionsetup{type=table}\caption{Completed tool calls and token counts for case 078. Input includes cached tokens. Output includes reasoning tokens.}
\label{tab:app-backend-resources}
{\footnotesize\setlength{\tabcolsep}{2pt}\renewcommand{\arraystretch}{1.0}\centering
\begin{tabular*}{\linewidth}{@{\extracolsep{\fill}}llrrrr@{}}
\toprule
\textbf{Model} & \textbf{Backend} & \textbf{Calls} & \textbf{Input} & \textbf{Cached} & \textbf{Output}\\
\midrule
\multirow{4}{*}{\shortstack[l]{GPT-6 Astra\\\textit{Codex}}} & pandas & 4 & 59,222 & 57,216 & 487\\
 & Polars & 4 & 59,643 & 57,344 & 559\\
 & Ibis & 9 & 165,901 & 154,624 & 1,891\\
 & PySpark & 5 & 134,076 & 126,976 & 1,337\\
\midrule
\multirow{4}{*}{\shortstack[l]{GPT-6.1 Sol\\\textit{Codex}}} & pandas & 3 & 57,575 & 52,352 & 475\\
 & Polars & 4 & 57,623 & 52,480 & 556\\
 & Ibis & 8 & 140,301 & 132,224 & 1,667\\
 & PySpark & 4 & 89,645 & 85,760 & 1,064\\
\midrule
\multirow{4}{*}{\shortstack[l]{Kimi K3\\\textit{OpenCode}}} & pandas & 5 & 38,315 & 36,560 & 504\\
 & Polars & 5 & 38,830 & 36,851 & 488\\
 & Ibis & 18 & 172,853 & 165,127 & 3,210\\
 & PySpark & 5 & 39,378 & 37,114 & 684\\
\midrule
\multirow{4}{*}{\shortstack[l]{GLM-5.3\\\textit{OpenCode}}} & pandas & 5 & 39,137 & 37,760 & 354\\
 & Polars & 5 & 39,293 & 37,824 & 394\\
 & Ibis & 10 & 87,389 & 84,352 & 1,257\\
 & PySpark & 5 & 40,300 & 38,080 & 746\\
\bottomrule
\end{tabular*}}
\end{minipage}\par}

\section{Additional Interaction Cases for RQ2}
\label{sec:appendix-interaction-cases}
We compare four pairs of Direct and Interactive runs to illustrate three findings from RQ2. For each task we hold the model and backend fixed and examine how the Interactive program used the reply. In IMDb, the reply introduced a filter that excluded the correct answer. In CRMArenaPro, a clarification helped Kimi K3 include the right orders in its sales total. GPT-6 Astra solved the same task in Direct mode. In the two PrepBench tasks, the simulated user supplied dates or a counting rule that the input alone cannot determine.

The diagrams paraphrase selected exchanges. The human avatar represents the simulated user. The two runs in each pair were independent. The check and cross marks report whether each complete run passed.

\subsection{A Misleading Reply Excludes the Correct Answer}
IMDb task~8 asks for the alphabetically first alternate name, character name, actress name, and title among eligible voice credits. The task imposes no substring filter on actress names. In Direct mode, GPT-6 Astra returned the reference actress, \emph{Aaron, Caroline}.

In the Interactive run, the simulated user mentioned a shared hint about case-sensitive matching when a task asks for names containing \texttt{An}. GPT-6 Astra asked whether to apply that filter to this task. The simulated user said yes. The program then filtered the names before sorting them, dropped \emph{Aaron, Caroline}, and returned \emph{Alborg, Ana Esther} (Fig.~\ref{fig:rq2_appendix_imdb8}).

\subsection{One Model Clarifies a Rule That Another Applies Unaided}
CRMArenaPro task~13 asks which salesperson had the highest total order sales over the past five months. The two programs that returned the correct salesperson selected orders by their effective dates. In its Direct run, Kimi K3 started with contracts signed during those five months. It used sales opportunities to find the customers associated with those contracts and counted orders only for those customers. This excluded orders from other customers even when their orders took effect within the five-month window. Kimi K3 therefore identified the wrong salesperson.

In a separate Interactive run, Kimi K3 asked how to tell whether an order was linked to a particular contract or sales opportunity. The simulated user explained that a shared customer or owner was insufficient to establish such a link. Kimi K3 used the order items to calculate sales for the orders in the five-month window and summed the amounts by order owner. It correctly identified the top salesperson. GPT-6 Astra used the same two tables, \texttt{Order} and \texttt{OrderItem}, and found the same salesperson in Direct mode (Fig.~\ref{fig:rq2_appendix_crm13}).

\medskip
\noindent\begin{minipage}[t]{.488\linewidth}\vspace{0pt}
\includegraphics[width=\linewidth]{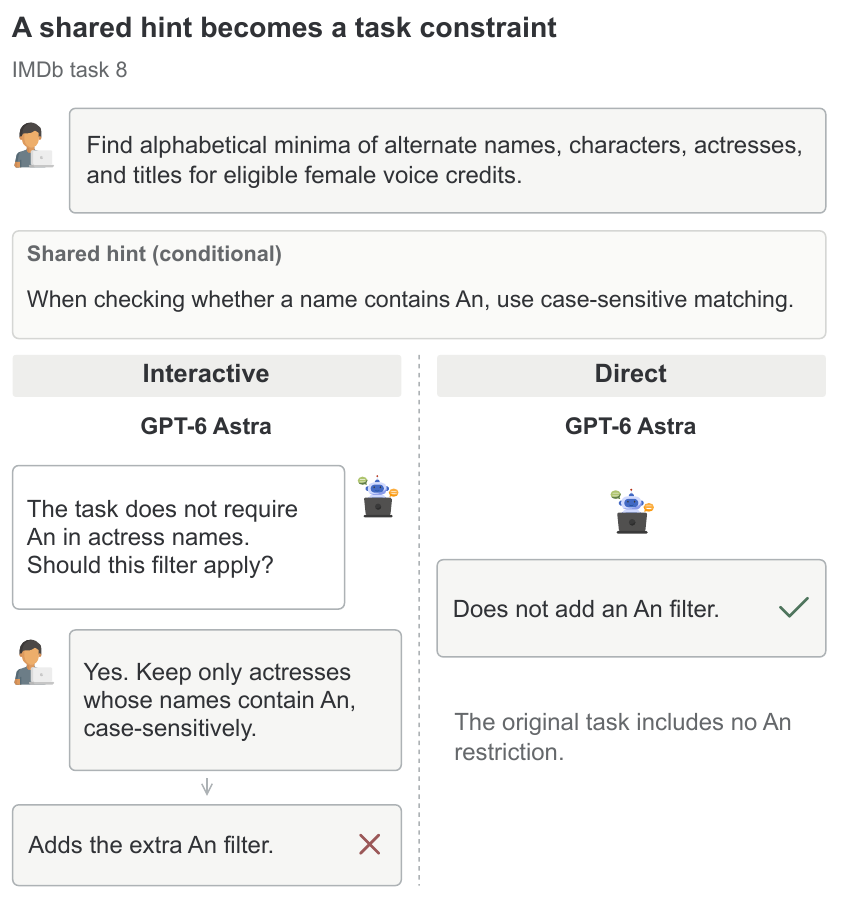}
\captionof{figure}{IMDb task 8 (GPT-6 Astra, PySpark). Direct passed. Interactive applied the extra name filter and failed.}
\label{fig:rq2_appendix_imdb8}
\end{minipage}\hfill
\begin{minipage}[t]{.488\linewidth}\vspace{0pt}
\includegraphics[width=\linewidth]{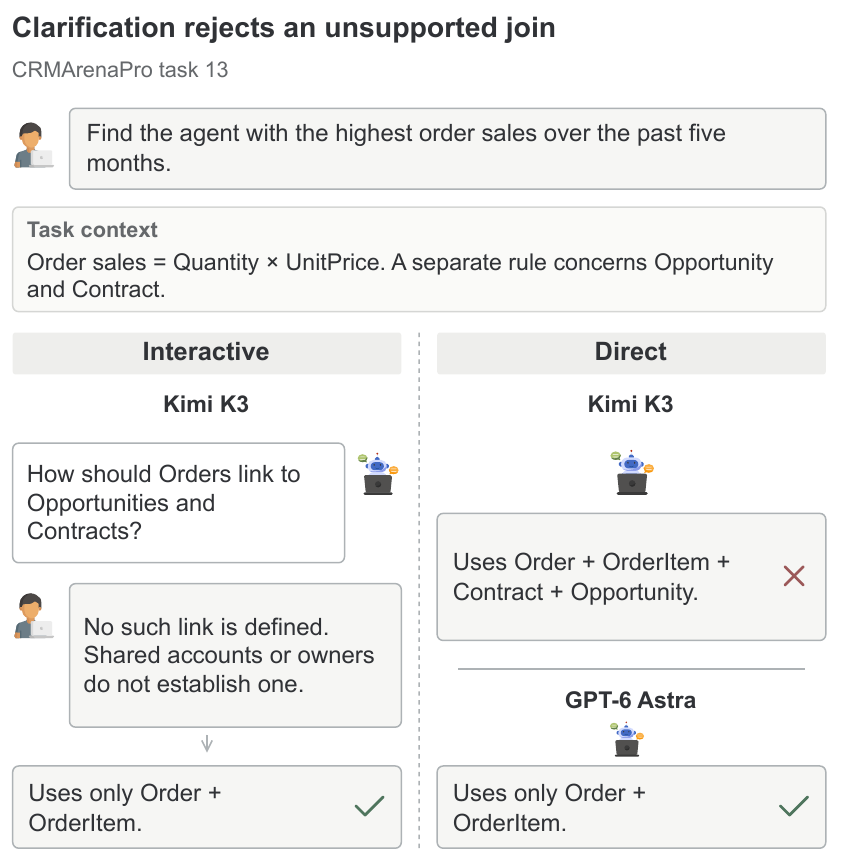}
\captionof{figure}{CRMArenaPro task 13 (pandas). Kimi K3 failed in Direct mode and passed in Interactive mode. GPT-6 Astra passed in Direct mode.}
\label{fig:rq2_appendix_crm13}
\end{minipage}\par

\subsection{The User Supplies Parameters the Data Cannot Determine}

\noindent\textbf{PrepBench 005. Which Monday?}
Two files record customer contacts by day of the week. PrepBench asks for a calendar date for each contact. In Direct mode, GPT-6 Astra used 1 January 1900 as a placeholder for the first Monday. That date is a Monday, but the files give no starting week that would identify the intended date.

In Interactive mode, GPT-6 Astra asked which weeks the files covered. The simulated user gave two starting dates, 17 June 2019 for the first file and 24 June 2019 for the second. The program used the two start dates to convert each weekday label into a calendar date. Its output passed evaluation (Fig.~\ref{fig:rq2_appendix_prep005}).

\noindent\textbf{PrepBench 124. What counts as one appearance?}
PrepBench asks GPT-6 Astra to rank Pok\'emon evolution groups by their appearances in the anime. Drowzee and Hypno belong to the same group and both appear in episode EP027. Drowzee also appears in EP078 and EP086. Four input rows thus cover three episodes for this group.

The Direct program counted rows and reported four appearances for Drowzee's group. In Interactive mode, GPT-6 Astra asked what to count when several group members appear in one episode. The simulated user said that each episode counts once per group. The program therefore counted distinct episodes and reported three for Drowzee's group (Fig.~\ref{fig:rq2_appendix_prep124}). The same run also clarified which groups were eligible and how to rank ties. The final program passed evaluation.

\medskip
\noindent\begin{minipage}[t]{.488\linewidth}\vspace{0pt}
\includegraphics[width=\linewidth]{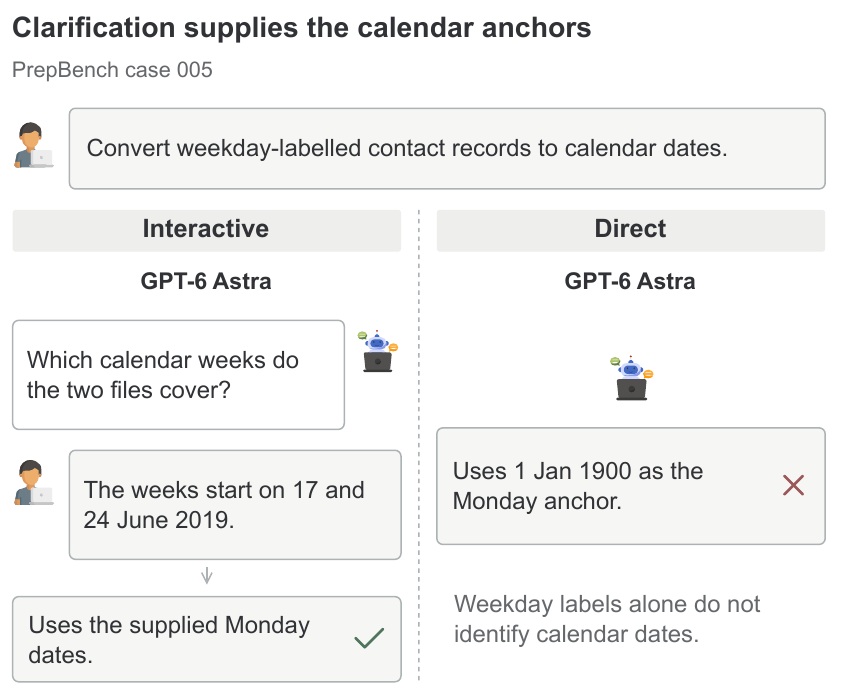}
\captionof{figure}{PrepBench case 005 (GPT-6 Astra, pandas). Direct's placeholder dates failed evaluation. Interactive used the two start dates supplied in the reply and passed.}
\label{fig:rq2_appendix_prep005}
\end{minipage}\hfill
\begin{minipage}[t]{.488\linewidth}\vspace{0pt}
\includegraphics[width=\linewidth]{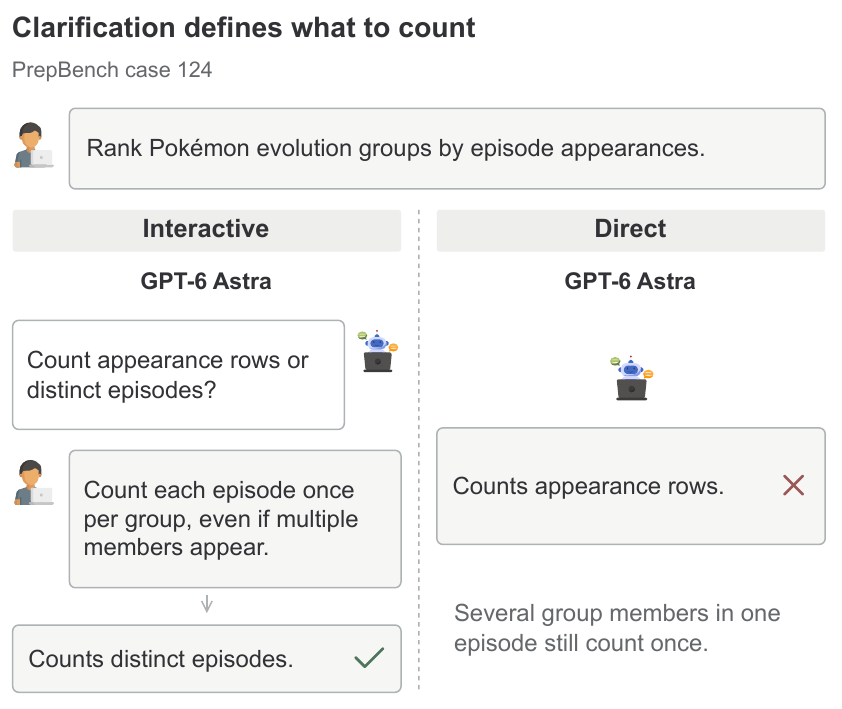}
\captionof{figure}{PrepBench case 124 (GPT-6 Astra, PySpark). Direct counted appearance rows and failed. Interactive counted distinct episodes per evolution group and passed.}
\label{fig:rq2_appendix_prep124}
\end{minipage}\par

\FloatBarrier
\clearpage
\endgroup

\end{document}